\documentclass[11pt,letterpaper]{article}
\usepackage[T1]{fontenc}
\usepackage{lmodern,amsmath,amssymb,amsthm,mathtools}
\usepackage[letterpaper,textwidth=6.55in,top=.83in,bottom=.85in]{geometry}
\usepackage{booktabs,array,tikz,titlesec,caption,enumitem}
\usepackage[hidelinks,bookmarksnumbered]{hyperref}
\usetikzlibrary{calc}
\ifdefined\pdfgentounicode\input{glyphtounicode}\pdfgentounicode=1\fi
\hypersetup{pdftitle={Entropy Functions on Two-Dimensional Faces of Polymatroidal Region of Degree Four—Part III: A Three-Dimensional Face Characterization Completes the Proof},pdfauthor={Shaocheng Liu and Qi Chen},pdfkeywords={entropy region, polymatroid, Latin square, orthogonal array, majorization}}
\renewcommand{\thesection}{\Roman{section}}

\titleformat{\section}{\centering\normalfont\large\scshape}{\thesection.}{.55em}{}
\titleformat{\subsection}{\normalfont\normalsize\itshape}{\Alph{subsection}.}{.48em}{}
\titlespacing*{\section}{0pt}{2.4ex plus .5ex}{1.1ex}
\titlespacing*{\subsection}{0pt}{1.9ex plus .4ex}{.7ex}
\numberwithin{equation}{section}
\newtheorem{theorem}{Theorem}[section]
\newtheorem{lemma}[theorem]{Lemma}
\newtheorem{proposition}[theorem]{Proposition}
\newtheorem{corollary}[theorem]{Corollary}

\setlist[enumerate]{leftmargin=*,topsep=3pt,itemsep=2pt,parsep=0pt}
\newcommand{\hh}{\mathbf h}
\newcommand{\rr}[1]{\mathbf{r}_{#1}}
\newcommand{\qq}{\mathbf q}
\newcommand{\ww}{\mathbf w}
\newcommand{\uu}{\mathbf u}
\newcommand{\TT}{\mathbf T}
\newcommand{\BB}{\mathbf B}
\newcommand{\MM}{\mathbf M}
\newcommand{\one}{\mathbf 1}
\newcommand{\Uhat}{\hat{U}^{4}_{3,5}}
\newcommand{\Utwo}{U_{2,4}}
\newcommand{\Uone}{U^{4}_{1,1}}
\newcommand{\cone}[1]{\langle #1\rangle}
\newcommand{\threeface}{\cone{\Uhat,\Utwo,\Uone}}
\newcommand{\threefacetitle}{\texorpdfstring{\(\threeface\)}{⟨Û⁴₃,₅, U₂,₄, U⁴₁,₁⟩}}
\newcommand{\VOA}{\operatorname{VOA}}
\newcommand{\MVOA}{\operatorname{MVOA}}
\newcommand{\supp}{\operatorname{supp}}
\newcommand{\Pcal}{\mathcal P}
\newcommand{\R}{\mathbb R}
\newcommand{\eps}{\varepsilon}
\definecolor{inkfig}{HTML}{20566A}
\definecolor{lowfig}{HTML}{8C4837}
\definecolor{palefig}{HTML}{D9E9EB}
\definecolor{gapfig}{HTML}{F6E5CC}
\newcommand{\sixLowerPath}{%
  (0.00000000000000,1.0000000000) -- (0.01000000000000,0.9959521179) -- (0.03000000000000,0.9861259478) --%
  (0.05000000000000,0.9752134519) -- (0.07000000000000,0.9635585027) -- (0.09000000000000,0.9513112817) --%
  (0.09250000000000,0.9497434935) -- (0.09375000000000,0.9489566969) -- (0.09437500000000,0.9485625800) --%
  (0.09468750000000,0.9483653427) -- (0.09472656250000,0.9482191283) -- (0.09476562500000,0.9476675503) --%
  (0.09484375000000,0.9465616605) -- (0.09500000000000,0.9443388601) -- (0.09625000000000,0.9260035866) --%
  (0.09750000000000,0.9066004805) -- (0.09875000000000,0.8859875887) -- (0.09937500000000,0.8751734466) --%
  (0.10000000000000,0.8639862942) -- (0.10100000000000,0.8452332127) -- (0.10200000000000,0.8252947201) --%
  (0.10250000000000,0.8148226069) -- (0.10300000000000,0.8039773732) -- (0.10362500000000,0.7898439387) --%
  (0.10425000000000,0.7749950720) -- (0.10487500000000,0.7593333710) -- (0.10550000000000,0.7427364232) --%
  (0.10581250000000,0.7340397661) -- (0.10596875000000,0.7295819352) -- (0.10604687500000,0.7273242254) --%
  (0.10612500000000,0.7225365401) -- (0.10643750000000,0.7027906243) -- (0.10675000000000,0.6823222839) --%
  (0.10706250000000,0.6610534339) -- (0.10737500000000,0.6388906258) -- (0.10768750000000,0.6157204421) --%
  (0.10800000000000,0.5914029476) -- (0.10825656883952,0.5704578178) -- (0.10851313767904,0.5484994769) --%
  (0.10876970651856,0.5253748760) -- (0.10889799093832,0.5133160351) -- (0.10902627535808,0.5008877143) --%
  (0.10914799093832,0.4887229611) -- (0.10926970651856,0.4761604506) -- (0.10939142209880,0.4631602595) --%
  (0.10951313767904,0.4496752660) -- (0.10963485325928,0.4356491885) -- (0.10975656883952,0.4210138783) --%
  (0.10987828441976,0.4056854875) -- (0.11000000000000,0.3895588816) -- (0.11012500000000,0.3720243833) --%
  (0.11025000000000,0.3533119657) -- (0.11031250000000,0.3434344897) -- (0.11037500000000,0.3331545412) --%
  (0.11043750000000,0.3224197561) -- (0.11050000000000,0.3111652967) -- (0.11051562500000,0.3082613454) --%
  (0.11052343750000,0.3067948537) -- (0.11052734375000,0.3061393229) -- (0.11053125000000,0.3061354167) --%
  (0.11056250000000,0.3061041667) -- (0.11062500000000,0.3060416667) -- (0.11075000000000,0.3059166667) --%
  (0.11100000000000,0.3056666667) -- (0.11109114282093,0.3055755238) -- (0.11109154251099,0.3048897575) --%
  (0.11109398858600,0.3004935236) -- (0.11109643466102,0.2956947917) -- (0.11109888073603,0.2903805241) --%
  (0.11110132681105,0.2843746888) -- (0.11110377288606,0.2773757072) -- (0.11110499592357,0.2733381925) --%
  (0.11110621896108,0.2687821848) -- (0.11110744199859,0.2634824115) -- (0.11110805351734,0.2604300337) --%
  (0.11110866503610,0.2569901775) -- (0.11110927655485,0.2529950487) -- (0.11110988807360,0.2481107929) --%
  (0.11111019383298,0.2451109069) -- (0.11111049959236,0.2414498348) -- (0.11111065247205,0.2392050151) --%
  (0.11111080535173,0.2364696999) -- (0.11111088179158,0.2347950356) -- (0.11111095823142,0.2327572989) --%
  (0.11111103467127,0.2299972852) -- (0.11111107289119,0.2279502603) -- (0.11111109200115,0.2264353483) --%
  (0.11111110155613,0.2253164575) -- (0.11111110633362,0.2244915657) -- (0.11111110872237,0.2238844395) --%
  (0.11111110991674,0.2234382800) -- (0.11111111051392,0.2231108786) -- (0.11111111081252,0.2228709431) --%
  (0.11111111111111,0.2222222222) -- (0.14000000000000,0.2208536962) -- (0.17000000000000,0.2187008645) --%
  (0.20000000000000,0.2157584751) -- (0.20102661286715,0.2156400538) -- (0.25000000000000,0.1666666667) --%
  (0.30000000000000,0.1166666667) -- (0.32707882607424,0.0895878406) -- (0.32830911955568,0.0827742592) --%
  (0.32892426629640,0.0789340157) -- (0.32953941303712,0.0747130476) -- (0.33015455977784,0.0700037520) --%
  (0.33076970651856,0.0646393656) -- (0.33138485325928,0.0583369191) -- (0.33169242662964,0.0546807817) --%
  (0.33200000000000,0.0505433453) -- (0.33225000000000,0.0466936361) -- (0.33250000000000,0.0422156793) --%
  (0.33275000000000,0.0367636234) -- (0.33287500000000,0.0334563542) -- (0.33300000000000,0.0295136620) --%
  (0.33307500000000,0.0266762857) -- (0.33315000000000,0.0232619187) -- (0.33322500000000,0.0188156387) --%
  (0.33326250000000,0.0158264719) -- (0.33328125000000,0.0139516699) -- (0.33330000000000,0.0116040343) --%
  (0.33331666666667,0.0086925324) -- (0.33332500000000,0.0064917597) -- (0.33332916666667,0.0048348127) --%
  (0.33333125000000,0.0035917517) -- (0.33333229166667,0.0026621851) -- (0.33333281250000,0.0019690664) --%
  (0.33333307291667,0.0014536100) -- (0.33333320312500,0.0010711929) -- (0.33333326822917,0.0007880960) --%
  (0.33333330078125,0.0005789424) -- (0.33333333333333,0.0000000000)}
\newcommand{\sixUpperPath}{%
  (0.00000000000000,1.0000000000) -- (0.01000000000000,0.9990861872) -- (0.03000000000000,0.9966910098) --%
  (0.05000000000000,0.9938697588) -- (0.09000000000000,0.9872512338) -- (0.09500000000000,0.9863406521) --%
  (0.10000000000000,0.9854121998) -- (0.10100000000000,0.9852243728) -- (0.10125000000000,0.9851773050) --%
  (0.10131250000000,0.9851655311) -- (0.10137500000000,0.9840129946) -- (0.10150000000000,0.9815676338) --%
  (0.10200000000000,0.9714340771) -- (0.10250000000000,0.9606968736) -- (0.10300000000000,0.9492954033) --%
  (0.10362500000000,0.9340003692) -- (0.10425000000000,0.9173886278) -- (0.10456250000000,0.9085256376) --%
  (0.10487500000000,0.8992509420) -- (0.10518750000000,0.8895292015) -- (0.10550000000000,0.8793200166) --%
  (0.10581250000000,0.8685768771) -- (0.10612500000000,0.8572458174) -- (0.10643750000000,0.8452636713) --%
  (0.10675000000000,0.8325557707) -- (0.10706250000000,0.8190328590) -- (0.10737500000000,0.8045868652) --%
  (0.10768750000000,0.7890849863) -- (0.10800000000000,0.7723611748) -- (0.10825656883952,0.7575700265) --%
  (0.10851313767904,0.7416645493) -- (0.10876970651856,0.7244553900) -- (0.10889799093832,0.7152877653) --%
  (0.10902627535808,0.7056960422) -- (0.10914799093832,0.6961633861) -- (0.10926970651856,0.6861651588) --%
  (0.10939142209880,0.6756493383) -- (0.10951313767904,0.6645539435) -- (0.10963485325928,0.6528042039) --%
  (0.10975656883952,0.6403086170) -- (0.10987828441976,0.6269533122) -- (0.11000000000000,0.6125937452) --%
  (0.11012500000000,0.5966036653) -- (0.11018750000000,0.5880551114) -- (0.11025000000000,0.5790820923) --%
  (0.11031250000000,0.5696328933) -- (0.11037500000000,0.5596448792) -- (0.11043750000000,0.5490410354) --%
  (0.11050000000000,0.5377249767) -- (0.11056250000000,0.5255735110) -- (0.11062500000000,0.5124251227) --%
  (0.11068750000000,0.4980612847) -- (0.11071875000000,0.4903322387) -- (0.11075000000000,0.4821742996) --%
  (0.11078125000000,0.4735254091) -- (0.11081250000000,0.4643076257) -- (0.11084375000000,0.4544208973) --%
  (0.11087500000000,0.4437333325) -- (0.11090625000000,0.4320652370) -- (0.11093750000000,0.4191612555) --%
  (0.11095312500000,0.4121332796) -- (0.11096875000000,0.4046376949) -- (0.11098437500000,0.3965886413) --%
  (0.11100000000000,0.3878714707) -- (0.11101139285262,0.3810055678) -- (0.11102278570523,0.3736178131) --%
  (0.11103417855785,0.3655951755) -- (0.11104557141046,0.3567787279) -- (0.11105696426308,0.3469329854) --%
  (0.11106266068939,0.3415154010) -- (0.11106835711569,0.3356829184) -- (0.11107405354200,0.3293430324) --%
  (0.11107974996831,0.3223642713) -- (0.11108544639462,0.3145489546) -- (0.11109114282093,0.3055755238) --%
  (0.11109154251099,0.3048897575) -- (0.11109398858600,0.3004935236) -- (0.11109643466102,0.2956947917) --%
  (0.11109888073603,0.2903805241) -- (0.11110132681105,0.2843746888) -- (0.11110377288606,0.2773757072) --%
  (0.11110499592357,0.2733381925) -- (0.11110621896108,0.2687821848) -- (0.11110744199859,0.2634824115) --%
  (0.11110805351734,0.2604300337) -- (0.11110866503610,0.2569901775) -- (0.11110927655485,0.2529950487) --%
  (0.11110988807360,0.2481107929) -- (0.11111019383298,0.2451109069) -- (0.11111049959236,0.2414498348) --%
  (0.11111065247205,0.2392050151) -- (0.11111080535173,0.2364696999) -- (0.11111088179158,0.2347950356) --%
  (0.11111095823142,0.2327572989) -- (0.11111103467127,0.2299972852) -- (0.11111107289119,0.2279502603) --%
  (0.11111109200115,0.2264353483) -- (0.11111110155613,0.2253164575) -- (0.11111110633362,0.2244915657) --%
  (0.11111110872237,0.2238844395) -- (0.11111110991674,0.2234382800) -- (0.11111111051392,0.2231108786) --%
  (0.11111111081252,0.2228709431) -- (0.11111111111111,0.2222222222) -- (0.14000000000000,0.2212700059) --%
  (0.20000000000000,0.2185699963) -- (0.20102661286715,0.2185180388) -- (0.25000000000000,0.2158437157) --%
  (0.30000000000000,0.2127329684) -- (0.32707882607424,0.2108889615) -- (0.33200000000000,0.2105416311) --%
  (0.33250000000000,0.2105061295) -- (0.33275000000000,0.2104883639) -- (0.33287500000000,0.2104794775) --%
  (0.33290625000000,0.2104772555) -- (0.33292187500000,0.2103881375) -- (0.33293750000000,0.2072911785) --%
  (0.33296875000000,0.2008486905) -- (0.33300000000000,0.1940352721) -- (0.33303750000000,0.1852869495) --%
  (0.33307500000000,0.1757882241) -- (0.33311250000000,0.1653544339) -- (0.33315000000000,0.1537139674) --%
  (0.33316875000000,0.1473168716) -- (0.33318750000000,0.1404388020) -- (0.33320625000000,0.1329760823) --%
  (0.33322500000000,0.1247831387) -- (0.33324375000000,0.1156446576) -- (0.33325312500000,0.1106216215) --%
  (0.33326250000000,0.1052185749) -- (0.33327187500000,0.0993514860) -- (0.33328125000000,0.0929012391) --%
  (0.33329062500000,0.0856893597) -- (0.33330000000000,0.0774269723) -- (0.33330416666667,0.0732951605) --%
  (0.33330833333333,0.0687865473) -- (0.33331250000000,0.0637954063) -- (0.33331666666667,0.0581571227) --%
  (0.33332083333333,0.0515897419) -- (0.33332291666667,0.0478028565) -- (0.33332500000000,0.0435311640) --%
  (0.33332708333333,0.0385641955) -- (0.33332812500000,0.0357045480) -- (0.33332916666667,0.0324828492) --%
  (0.33333020833333,0.0287424284) -- (0.33333125000000,0.0241716352) -- (0.33333177083333,0.0213654846) --%
  (0.33333229166667,0.0179421981) -- (0.33333255208333,0.0158439708) -- (0.33333281250000,0.0132881676) --%
  (0.33333307291667,0.0098211507) -- (0.33333320312500,0.0072450924) -- (0.33333326822917,0.0053355185) --%
  (0.33333330078125,0.0039230094) -- (0.33333331705729,0.0028802103) -- (0.33333332519531,0.0021117260) --%
  (0.33333332926432,0.0015463255) -- (0.33333333129883,0.0011309711) -- (0.33333333231608,0.0008262717) --%
  (0.33333333282471,0.0006030390) -- (0.33333333333333,0.0000000000)}
\newcommand{\sixInsetPath}{%
  (1.52000000000000,0.9300000000) -- (1.52214366281806,0.9787972572) -- (1.52857465193390,1.0202357097) --%
  (1.53929296930811,1.0588958735) -- (1.55429861820513,1.0957513880) -- (1.57359160321266,1.1312646665) --%
  (1.59717193021495,1.1657080642) -- (1.62503960640979,1.1992615444) -- (1.65719464029881,1.2320530139) --%
  (1.69363704169719,1.2641781086) -- (1.73436682172635,1.2957110608) -- (1.77938399281643,1.3267111720) --%
  (1.82868856870623,1.3572269122) -- (1.88228056444084,1.3872986417) -- (1.94015999637888,1.4169604915) --%
  (2.00232688218281,1.4462417029) -- (2.06878124082863,1.4751676093) -- (2.13952309258645,1.5037603705) --%
  (2.21455245905938,1.5320395344) -- (2.29386936314465,1.5600224732) -- (2.37747382904573,1.5877247281) --%
  (2.46536588228207,1.6151602835) -- (2.55754554967454,1.6423417908) -- (2.65401285936483,1.6692807497) --%
  (2.75476784078631,1.6959876590) -- (2.85981052469808,1.7224721418) -- (2.96914094316548,1.7487430504) --%
  (3.08275912955037,1.7748085560) -- (3.20066511853549,1.8006762238) -- (3.32285894611225,1.8263530782) --%
  (3.44934064957346,1.8518456590) -- (3.58011026753521,1.8771600696) -- (3.71516783990769,1.9023020194) --%
  (3.85451340791951,1.9272768608) -- (3.99814701410554,1.9520896216) -- (4.14606870231663,1.9767450337) --%
  (4.29827851770746,2.0012475583) -- (4.45477650673896,2.0256014090) -- (4.61556271718564,2.0498105711) --%
  (4.78063719814527,2.0738788204) -- (4.95000000000000,2.0978097387)}
\newcommand{\sixExactInset}{%
  \begin{scope}[x=1cm,y=1cm,font=\scriptsize,line cap=round,line join=round]
    \draw[black!24,fill=white,rounded corners=2pt] (.68,.28) rectangle (5.38,2.60);
    \node[anchor=west,inner sep=0pt,font=\scriptsize\bfseries,text=inkfig]
       at (.92,2.39){Exact boundary near \(1/9\)};
    \draw[black!60,line width=.38pt] (1.52,2.20)--(1.52,.93)--(5.07,.93);
    \foreach \y/\lbl in {.93/{2/9},1.463671/{.26},2.028734/{.30}}{
      \draw[black!55,line width=.32pt] (1.46,\y)--(1.52,\y);
      \node[anchor=east,inner sep=1pt] at (1.44,\y) {\(\lbl\)};
    }
    \foreach \x/\lbl in {1.52/{0},3.272808/{10},4.95/{19.57}}{
      \draw[black!55,line width=.32pt] (\x,.93)--(\x,.87);
      \node[anchor=north,inner sep=1pt] at (\x,.87){\(\lbl\)};
    }
    \node at (3.24,.465){\(10^6(1/9-a)\)};
    \draw[inkfig,line width=.92pt] \sixInsetPath;
    \fill (1.52,.93) circle[radius=1.05pt];
    \fill (4.95,2.097810) circle[radius=1.05pt];
  \end{scope}%
}

\newcommand{\sixSectionEnd}{2.58496250072}
\newcommand{\sixRegion}[2]{
  \fill[palefig] (0,0)--(#1,0)--(#1,#2)--(0,#2)--cycle;
  \fill[gapfig] \sixUpperPath -- (0,0) -- cycle;
  \fill[white] \sixLowerPath -- (0,0) -- cycle;
}
\newcommand{\sixEdges}[1]{
  \draw[lowfig,line width=#1,dash pattern=on 2.5pt off 1.6pt] \sixLowerPath;
  \draw[inkfig,line width=#1] \sixUpperPath -- (\sixSectionEnd,0);
}
\newcommand{\sixContacts}[1]{
  \foreach \ax/\cy in {0/1,0.11111111111/0.22222222222,0.33333333333/0}
    \fill (\ax,\cy) circle[radius=#1];
}
\newcommand{\sixKey}{%
  \begin{tikzpicture}[font=\footnotesize,baseline=-.5ex]
    \draw[inkfig,line width=1.05pt] (0,0)--(.55,0)
       node[right,black]{Inner bound};
    \draw[lowfig,line width=1.05pt,dash pattern=on 2.5pt off 1.6pt]
       (3.02,0)--(3.57,0) node[right,black]{Outer bound};
    \filldraw[fill=gapfig,draw=lowfig!48,line width=.3pt]
       (6.23,-.10) rectangle (6.76,.10);
    \node[anchor=west] at (6.76,0){Between the bounds};
  \end{tikzpicture}%
}
\allowdisplaybreaks[1]
\begin{document}
\begin{center}
{\LARGE\bfseries
Entropy Functions on Two-Dimensional Faces\\
of Polymatroidal Region of Degree Four---Part III:\\
A Three-Dimensional Face Characterization\\
Completes the Proof\par}
\medskip
{\large Shaocheng Liu and Qi Chen\par}
\smallskip
{\small
\href{mailto:lsc@stu.xidian.edu.cn}{\nolinkurl{lsc@stu.xidian.edu.cn}},\quad
\href{mailto:qichen@xidian.edu.cn}{\nolinkurl{qichen@xidian.edu.cn}}\par
School of Telecommunications Engineering, Xidian University, Xi’an 710071, China\par}
\end{center}
{\small\noindent\textbf{\textit{Abstract}---}Parts~I and~II characterized the entropy functions on 57 of the 59 symmetry types of two-dimensional faces of the polymatroidal region of degree four. Part~II gave inner and outer bounds for the remaining two types. We settle both cases by studying two facets of \(\threeface\) that meet along the extreme ray generated by the uniform matroid \(\Utwo\). In ray coordinates \((a,b,c)\), the bounds differ only on the section \(a+b=\log_2 6\). On \(\cone{\Utwo,\Uone}\) (\(a=0\)), fractional transversal covers of Latin squares show that the inner bound \(c\ge1\) is tight. On \(\cone{\Uhat,\Utwo}\) (\(c=0\)), we extend the inner bound from \(a\ge1\) to \(a\ge1/3\) and prove necessity by majorization. A characterization by weighted orthogonal arrays determines all sections \(a+b=\log_2 v\) for positive integers \(v\ne6\). For \(v=6\), let \(g_6(a)\) denote the least attainable \(c\). We prove \(g_6(1/9)=2/9\), bound \(g_6\) throughout the section, and determine it exactly near \(0\), \(1/9\), and \(1/3\).\par}

\smallskip
{\small\noindent\textbf{\textit{Index Terms}---}Entropy function, polymatroidal region, orthogonal array, Latin square, majorization.\par}

\section{Introduction}\label{sec:intro}
Let \(N_n=\{1,\ldots,n\}\). The \emph{entropy function} of a finite-valued random vector \(\mathbf X=(X_i:i\in N_n)\) is \(\hh(A)=H(X_A)\), where \(X_A=(X_i:i\in A)\) for \(A\subseteq N_n\) and \(\hh(\varnothing)=0\). These functions form the \emph{entropy region} \(\Gamma_n^*\). The Shannon inequalities give \(\Gamma_n^*\subseteq\Gamma_n\), where the \emph{polymatroidal region} \(\Gamma_n\) is the cone of polymatroids on \(N_n\) \cite{yeung}. For \(n\ge4\), the Zhang--Yeung inequality implies \(\overline{\Gamma_n^*}\subsetneq\Gamma_n\) \cite{zy}, and Mat\'u\v{s} proved that \(\overline{\Gamma_n^*}\) is nonpolyhedral \cite{matus07}.

Which polymatroids on a face \(F\) of \(\Gamma_n\) are entropy functions? Even if \(F\subseteq\overline{\Gamma_n^*}\), the set \(F^*=F\cap\Gamma_n^*\) can be discrete, as on the extreme ray generated by the uniform matroid \(\Utwo\). The elemental inequalities tight on \(F\) impose conditional independence and functional dependence constraints of the kind that arise in network coding \cite{yan}. On matroidal extreme rays of rank at least two, these constraints force the support of \(\mathbf X\) to be a variable-strength orthogonal array \cite{ccb21,ccb25}. For two-dimensional faces of \(\Gamma_3\), Mat\'u\v{s} \cite{matus06} and Chen and Yeung \cite{cy12} characterized the two nontrivial symmetry types.

Part~I \cite{part1} classified the two-dimensional faces of \(\Gamma_4\) into 59 types under permutations of \(N_4\) and characterized the entropy functions on 49 types. Part~II \cite{part2} settled eight more, bringing the total to 57, and gave inner and outer bounds for the remaining two.

We identify a matroid or polymatroid \(M\) with its rank function \(\rr{M}\) when the meaning is clear. We write \(\cone{M_1,\ldots,M_k}\) for the cone generated by \(M_1,\ldots,M_k\) (\emph{\(V\)-representation}). The two remaining types have representatives
\begin{equation}
 F_1=\cone{\Utwo,\Uone},\qquad F_2=\cone{\Uhat,\Utwo}.
 \label{eq:twofacets}
\end{equation}
The two faces meet along the extreme ray generated by \(\Utwo\). The smallest face containing both is \(G=\threeface\). Write \(a,b,c\) for the coefficients of its generators in the order displayed. Then \(F_1\) and \(F_2\) are the facets \(a=0\) and \(c=0\), respectively.

On \(G\), the four variables are pairwise independent, and \(X_4\) together with any one of \(X_1,X_2,X_3\) determines the other two. These constraints force \(X_1,X_2,X_3\) to be uniform on sets of a common size \(v\), so \(a+b=\log v\), with logarithms to base two. Given \(X_4\), the triple \((X_1,X_2,X_3)\) is a uniformly chosen row of a \(v\times3\) array in which each column lists all \(v\) symbols once.

Conversely, choose an array at random and draw a row uniformly. If each pair of columns gives all \(v^2\) ordered pairs with equal probability, taking \(X_4\) to be the array label gives an entropy function on \(G\). The distribution on arrays fixes \(a=H(X_3\mid X_1,X_2)\). The least possible \(c\) for this distribution is the uncertainty about the array given the row. Appending independent randomness to \(X_4\) gives every larger \(c\).

For \(v\ge3\), \(v\ne6\), orthogonal Latin squares show that every polymatroid in the section \(a+b=\log v\) is an entropy function. For \(v=1,2\), the entropy functions form the rays \((0,0,c)\) and \((1,0,c)\), respectively, with \(c\ge0\). At \(v=6\), let \(g_6(a)\) denote the least attainable \(c\) at a given \(a\). The questions left open in Part~II ask for \(g_6(0)\) and the zero set of \(g_6\).

On \(F_1\), Part~II conjectured that the inner bound \(c\ge1\) is tight \cite[Theorem~9 and the subsequent remark]{part2}. We prove \(g_6(0)=1\). In an optimal construction, two equiprobable transversals of a Latin square pass through each cell, leaving one bit of uncertainty. On \(F_2\), Part~II established attainability for \(1\le a\le\log6\) and excluded \(a=0\) \cite[Theorem~16]{part2}. A partial Latin cube extends the attainable interval to \([1/3,\log6]\), and majorization proves that \(g_6\) vanishes exactly there. This completes the characterization for all 59 types.

Inside the section of order six, the lower bound \(g_6(a)\ge1/3-a\) is attained only at \(a=1/9\) and \(a=1/3\). We determine \(g_6\) just to the right of zero, on both sides of \(1/9\), and just to the left of \(1/3\). On these four open intervals, every minimizing law uses exactly sixteen arrays. The proof reduces the search to edges of the polytope of array laws.

Section~\ref{sec:pre} gives the preliminaries. Section~\ref{sec:G} establishes the array characterization and settles \(v\ne6\). Section~\ref{sec:faces} treats the proper faces of \(G\). Section~\ref{sec:six} gives the bounds and exact local formulas at order six. Section~\ref{sec:discussion} discusses the remaining questions.

\section{Preliminaries}\label{sec:pre}
We measure entropy in bits and set \(0\log0=0\). Unless stated otherwise, each variable takes finitely many values, all of positive probability. In set expressions, \(i\) abbreviates \(\{i\}\) and \(ijK\) abbreviates \(\{i,j\}\cup K\).

\subsection{Integer polymatroids and extreme rays}
A \emph{polymatroid} \(M\) on \(N_n\) has a nondecreasing \emph{rank function} \(\rr{M}\colon 2^{N_n}\to\R_{\ge0}\) with \(\rr{M}(\varnothing)=0\). Submodularity requires that for all \(A,B\subseteq N_n\),
\[
 \rr{M}(A)+\rr{M}(B)\ge\rr{M}(A\cap B)+\rr{M}(A\cup B).
\]
If \(\rr{M}\) is integer-valued, \(M\) is an \emph{integer polymatroid}. If, in addition, each singleton has rank at most one, \(M\) is a \emph{matroid}. An element of rank zero is a \emph{loop}. The \emph{uniform matroid} \(U_{k,n}\) has rank function \(\rr{U_{k,n}}(A)=\min\{k,|A|\}\).

A \emph{polyhedral cone} is an intersection of finitely many closed homogeneous linear half-spaces. Its intersection with a supporting hyperplane is a \emph{face}. The cone itself is the \emph{improper face}. A face of dimension one is an \emph{extreme ray}, and a face of codimension one is a \emph{facet}. A cone containing no line is \emph{pointed}. Each face of a pointed polyhedral cone is generated by its extreme rays. Write \(H_{\hh}(i\mid K)=\hh(iK)-\hh(K)\). The facets of \(\Gamma_n\) correspond to the \emph{elemental inequalities}
\begin{align}
 H_{\hh}(i\mid N_n\setminus i)&=\hh(N_n)-\hh(N_n\setminus i)\ge0, \notag\\
 I_{\hh}(i;j\mid K)&=\hh(iK)+\hh(jK)-\hh(K)-\hh(ijK)\ge0 .
 \label{eq:elemental}
\end{align}
Here \(i\in N_n\) in the first line, and \(i<j\) and \(K\subseteq N_n\setminus ij\) in the second. For \(n=4\) these give 28 facets. Since the coefficients are integers, each extreme ray has a unique \emph{primitive integer generator} \(M\) whose ranks have greatest common divisor one. In the notation of Part~I \cite[eq.~(II.B.3)]{part1}, this ray is
\[
 E_{\rr{M}}=\{a\,\rr{M}:a\ge0\}.
\]
The 41 extreme rays of \(\Gamma_4\) fall into 11 symmetry types, listed in Table~I of both Part~I \cite{part1} and Part~II \cite{part2}. We use three of these types.

Let \(\one_{\{P\}}\) be the \emph{indicator function} of \(P\), equal to \(1\) if \(P\) holds and \(0\) otherwise. For \(A\subseteq N_4\), the three rank functions are
\begin{equation}
 \rr{\Uhat}(A)=\min\{3,\,|A|+\one_{\{4\in A\}}\},\quad
 \rr{\Utwo}(A)=\min\{2,|A|\},\quad
 \rr{\Uone}(A)=\one_{\{4\in A\}} .
 \label{eq:ranks}
\end{equation}
Grouping two elements of \(U_{3,5}\) into element \(4\) gives \(\Uhat\), in which \(4\) has rank two. In \(\Uone\), only \(4\) is a nonloop. The ray \(E_{\rr{\Utwo}}\) is the intersection of the faces in \eqref{eq:twofacets}.

\subsection{VOAs and MVOAs}
For a positive integer \(v\), let \(I_v=\{0,\ldots,v-1\}\). In an array \(\TT\) with columns indexed by \(N_n\), the distinct symbols of a column are its \emph{levels}. Write \(\TT(A)\) for the subarray on columns \(A\subseteq N_n\). The \emph{multiplicity} of a row is the number of times it occurs in the subarray.

Let \(v\ge2\) and let \(M\) be a loopless integer polymatroid of rank \(r=\rr{M}(N_n)\ge2\). Consider a \(v^r\times n\) array \(\TT\) with entries in column \(i\) drawn from \(I_{v^{\rr{M}(i)}}\).

When \(M\) is a matroid, every column uses \(I_v\). The array is a \emph{variable-strength orthogonal array} \(\VOA(M,v)\) of level \(v\) if, for every \(A\subseteq N_n\), each distinct row of \(\TT(A)\) has multiplicity \(v^{r-\rr{M}(A)}\) \cite[Def.~3]{ccb25}.

For a general \(M\) as above, the same rule defines a \emph{mixed-level variable-strength orthogonal array} \(\MVOA(M,v)\) of \emph{base level} \(v\) \cite[Def.~10]{ccb25}. Column \(i\) then has \(v^{\rr{M}(i)}\) levels. Thus a VOA of level \(v\) is an MVOA in which every column has the same \(v\) levels.

In either case, a uniformly sampled row projects onto \(v^{\rr{M}(A)}\) equiprobable rows of \(\TT(A)\), giving the entropy function \((\log v)\rr{M}\). We extend this convention to rank one, represent loops by constant columns, and allow one row when \(v=1\).

A \emph{Latin square} \(L\) of order \(v\) is a \(v\times v\) array in which each symbol of \(I_v\) occurs once in each row and column. Its triples \((i,j,L(i,j))\) form a \(\VOA(U_{2,3},v)\). A \emph{transversal} consists of \(v\) cells meeting each row, column, and symbol once. Its triples form a \(\VOA(U_{1,3},v)\).

Two Latin squares are \emph{orthogonal} if their superposition contains each ordered pair exactly once. Recording the row, column, and two entries of each cell gives a \(\VOA(U_{2,4},v)\), and conversely. Such squares exist for \(v>1\) exactly when \(v\notin\{2,6\}\) \cite{bsp,stinson}. Hence the entropy functions on the extreme ray generated by \(\Utwo\) are precisely \((\log v)\rr{\Utwo}\) for positive integers \(v\notin\{2,6\}\) \cite{ccb25,part1}.

For \(\Uhat\), consider the \(v^3\) rows
\begin{equation}
 (i,j,k,(j-i,k-i)),\qquad i,j,k\in\mathbb Z/v\mathbb Z .
 \label{eq:fullcube}
\end{equation}
The fourth entries form a \emph{Latin cube of the second kind} \cite{part2}. Each of the \(v^2\) symbols occurs once in every layer obtained by fixing one coordinate. Thus the fourth entry and any one of the first three determine the row. Since every triple occurs once, \eqref{eq:fullcube} is an \(\MVOA(\Uhat,v)\). Section~\ref{sec:G} shows that the resulting functions \((\log v)\rr{\Uhat}\) exhaust the entropy functions on this ray.

For \(\Uone\), only \(X_4\) can vary, giving every \(c\rr{\Uone}\) with \(c\ge0\). Indeed, on \(m\) symbols entropy varies continuously from \(0\) to \(\log m\) along the segment from a point mass to the uniform distribution.

\subsection{Majorization}
Arrange two probability vectors \(\mathbf p,\qq\) in nonincreasing order and pad the shorter one with zeros. We say that \(\qq\) \emph{majorizes} \(\mathbf p\), written \(\mathbf p\preceq\qq\), if \(\sum_{i=1}^k p_i\le\sum_{i=1}^k q_i\) for every \(k\). The same definition applies to vectors of equal total mass. Shannon entropy is \emph{strictly Schur-concave} \cite{moa}, so
\begin{equation}
 \mathbf p\preceq\qq\ \Longrightarrow\ H(\mathbf p)\ge H(\qq),
 \label{eq:schur}
\end{equation}
with equality exactly when the positive entries agree up to permutation. We write \(x^{(m)}\) for \(m\) copies of \(x\) and \(h_2(t)=-t\log t-(1-t)\log(1-t)\) for the \emph{binary entropy function}.

\section{Characterization of entropy functions on \threefacetitle}\label{sec:G}
\subsection{The face and its coordinates}
Let \(G\) consist of the polymatroids \(\hh\in\Gamma_4\) satisfying
\begin{align}
 \hh(ij)&=\hh(i)+\hh(j) &&(i<j,\ i,j\in N_4),\notag\\
 \hh(i4)&=\hh(N_4) &&(i\in N_3).
 \label{eq:G}
\end{align}
These supporting hyperplanes give the \emph{\(H\)-representation} of \(G\) within \(\Gamma_4\). For an entropy function, the two lines express pairwise independence and recovery of \(\mathbf X\) from \((X_i,X_4)\) for each \(i\in N_3\), respectively.

\begin{proposition}\label{prop:coordinates}
The face \(G\) defined by \eqref{eq:G} is simplicial. A polymatroid \(\hh\) belongs to \(G\) if and only if it has the form
\begin{equation}
 \hh=a\rr{\Uhat}+b\rr{\Utwo}+c\rr{\Uone},\qquad (a,b,c)\in\R_{\ge0}^3.
 \label{eq:coordinates}
\end{equation}
The \(V\)-representation is \(G=\threeface\). The unique coefficients \(a,b,c\), called the \emph{ray coordinates} of \(\hh\), satisfy
\begin{align}
 \hh(i)&=a+b\quad(i\le3),& \hh(4)&=2a+b+c,\notag\\
 \hh(ij)&=2(a+b)\quad(i<j\le3),& \hh(123)&=3a+2b,\notag\\
 \hh(A)&=3a+2b+c &&(4\in A,\ |A|\ge2),\label{eq:values}\\[-.4ex]
 a&=H_{\hh}(3\mid12),&
 b&=I_{\hh}(1;2\mid3),\qquad c=H_{\hh}(4\mid123).\notag
\end{align}
\end{proposition}
\begin{proof}
For \(\hh\in G\), \eqref{eq:G} gives \(\hh(i)=\hh(N_4)-\hh(4)\) for \(i\in N_3\), so each pair in \(N_3\) has rank \(2\hh(1)\). Monotonicity gives \(\hh(A)=\hh(N_4)\) whenever \(4\in A\) and \(|A|\ge2\). The last line of \eqref{eq:values} therefore defines nonnegative coefficients \(a=\hh(123)-2\hh(1)\), \(b=3\hh(1)-\hh(123)\), and \(c=\hh(N_4)-\hh(123)\). Hence \(\hh(1)=a+b\), which gives the remaining identities in \eqref{eq:values} and, by \eqref{eq:ranks}, the representation \eqref{eq:coordinates}. Conversely, each generator satisfies \eqref{eq:G}. The recovery formulas give uniqueness, so the three generators are linearly independent.
\end{proof}
In the relative interior of \(G\), exactly twelve inequalities in \eqref{eq:elemental} are tight, namely
\[
 H_{\hh}(i\mid N_4\setminus i)=0\ (i\in N_3),\qquad
 I_{\hh}(i;j)=0\ (i<j),\qquad
 I_{\hh}(i;j\mid k4)=0\ (\{i,j,k\}=N_3).
\]
The other slacks are \(a,b,c,a+b\) with multiplicities \(3,3,1,9\), respectively. Since \(F_1\cup F_2\) contains all three extreme rays, \(G\) is the smallest face containing both facets.

\subsection{A characterization by conditional arrays}
Let \(\mathbf X\) have entropy function \(\hh\in G\) and put \(Y=(X_1,X_2,X_3)\). List the support of \(\mathbf X\) as a four-column array. For each value \(z\) of \(X_4\), take the rows ending in \(z\) and delete their last column. This \emph{conditional array} \(\TT_z\) lists the possible values of \(Y\) given \(X_4=z\).

Every symbol of \(X_i\), \(i\le3\), occurs in column \(i\) of \(\TT_z\) by independence of \(X_i\) and \(X_4\). It occurs only once because \((X_i,X_4)\) determines \(Y\). Thus for any row \(\mathbf x=(x_1,x_2,x_3)\) of \(\TT_z\),
\[
 \Pr(Y=\mathbf x\mid X_4=z)=\Pr(X_i=x_i\mid X_4=z)=\Pr(X_i=x_i),\qquad i=1,2,3.
\]
Any two symbols from different columns occur together in some \(\TT_z\) by pairwise independence. Hence all three marginals are uniform on sets of the same size \(v\), and every row has conditional probability \(1/v\).

Relabel the symbols by \(I_v\) and sort the rows by the first column. Each \(\TT_z\) is then a \(\VOA(U_{1,3},v)\) with rows \((i,\pi_z(i),\sigma_z(i))\), \(i\in I_v\). The set \(\mathcal T_v\) of such arrays has cardinality \((v!)^2\), one for each ordered pair of permutations.

Different values of \(X_4\) can give the same array. Give each distinct array one label and let \(T\) be the label of \(\TT_{X_4}\). Its distribution, the \emph{array law}, is the vector \(\qq=(q_{\TT})_{\TT\in\mathcal T_v}\) of length \((v!)^2\), where \(q_{\TT}=\sum_{z:\,\TT_z=\TT}\Pr(X_4=z)\).

An array \(\TT\) \emph{covers} \((u,w)_{ij}\) if some row has entries \(u,w\) in columns \(i,j\), respectively. That row is unique, so the array contributes \(q_{\TT}/v\) to \(\Pr(X_i=u,X_j=w)=1/v^2\). Thus \(\qq\) belongs to the \emph{probability polytope}
\begin{equation}
 \Pcal_v=\left\{\qq\ge0:\ 
 \sum_{\TT\ {\rm covering}\ (u,w)_{ij}}q_{\TT}=\frac1v
 \quad (1\le i<j\le3,\ u,w\in I_v)\right\}.
 \label{eq:P}
\end{equation}
We call the equalities in \eqref{eq:P} the \emph{pair-cover equations}. Summing over \(w\) for fixed \(i,j,u\) gives \(\sum_{\TT}q_{\TT}=1\).

Conversely, for any \(\qq\in\Pcal_v\), choose an array according to \(\qq\) and draw a row uniformly. The resulting \emph{triple law} \(\ww=(w_{\mathbf x})_{\mathbf x\in I_v^3}\) satisfies
\[
 w_{\mathbf x}=\Pr(Y=\mathbf x)=\frac1v\sum_{\TT:\,\mathbf x\text{ is a row of }\TT}q_{\TT},
 \qquad \ww=\frac1v\BB\qq .
\]
The \(v^3\times(v!)^2\) \emph{incidence matrix} \(\BB\) has one row per triple \(\mathbf x\in I_v^3\) and one column per array \(\TT\in\mathcal T_v\). Its entry \(B_{\mathbf x,\TT}\) is \(1\) if \(\mathbf x\) is a row of \(\TT\) and \(0\) otherwise.

Define
\begin{equation}
 A(\qq)=H(\ww)-2\log v,\qquad C(\qq)=H(\qq)+\log v-H(\ww).
 \label{eq:AC}
\end{equation}
Since \(H(X_1,X_2)=2\log v\) and \(H(Y\mid T)=\log v\), these are \(A(\qq)=H(X_3\mid X_1,X_2)\) and \(C(\qq)=H(T\mid Y)\).
\begin{theorem}[Array characterization]\label{thm:model}
A polymatroid \(\hh\in\threeface\) with ray coordinates \((a,b,c)\) is an entropy function if and only if there exist a positive integer \(v\) and a distribution \(\qq\in\Pcal_v\) such that
\begin{equation}
 a+b=\log v,\qquad a=A(\qq),\qquad c\ge C(\qq).
 \label{eq:model}
\end{equation}
\end{theorem}
\begin{proof}
For an entropy function, the preceding construction gives \(\qq\in\Pcal_v\) with \(a+b=H(X_1)=\log v\) and \(a=A(\qq)\) by \eqref{eq:values}. Since \(T\) is a function of \(X_4\), we have \(c=H(X_4\mid Y)\ge H(T\mid Y)=C(\qq)\).

Conversely, sample an array and a row as above. Equation~\eqref{eq:P} gives pairwise independence of \(X_1,X_2,X_3\). Each is uniform given \(T\) and, together with \(T\), determines \(Y\). Thus \(X_4=T\) satisfies \eqref{eq:G} and attains \(c=C(\qq)\). Taking \(X_4=(T,Z)\) with \(Z\) independent of \((T,Y)\) and \(H(Z)=c-C(\qq)\) gives any prescribed \(c\ge C(\qq)\).
\end{proof}
Equivalently, a weighted support array gives an entropy function on \(G\) precisely when each class of rows ending in \(z\) yields a \(\TT_z\in\mathcal T_v\) after relabeling, each such row has probability \(\Pr(X_4=z)/v\), and the combined array weights satisfy \eqref{eq:P}.

The characterization extends to countable alphabets of finite entropy. Uniformity forces the first three alphabets to be finite. At most \((v!)^2\) labels remain after merging equal arrays, and a finite \(Z\) suffices.

On the \emph{section of order \(v\)}, given by \(a+b=\log v\), define the \emph{boundary function}
\begin{equation}
 g_v(a)=\min_{\qq\in\Pcal_v,\ A(\qq)=a} C(\qq),\qquad 0\le a\le\log v,
 \label{eq:gv}
\end{equation}
with \(\min\varnothing=+\infty\). For a nonempty constraint set, compactness and continuity ensure attainment. Thus \(c\) is attainable at \(a\) exactly when \(c\ge g_v(a)\). By \eqref{eq:AC}, \(A(\qq)+C(\qq)=H(\qq)-\log v\).
\subsection{Sections of \threefacetitle{} for \texorpdfstring{\(v\ne6\)}{v ≠ 6}}
\begin{figure}[!htb]
\centering
\def\axG{2.16}\def\ayG{.52}
\def\bxG{-1.54}\def\byG{.86}
\def\czG{1.68}
\def\edgeEndG{1.55}  
\def\paintHeightG{2.24}  
\definecolor{Gsheetfill}{HTML}{459DB8}
\colorlet{gapfig}{orange!22!gapfig}
\newcommand{\upwardMaskG}[3]{
  \pgfdeclareverticalshading{#1Alpha}{100bp}{%
    color(0bp)=(pgftransparent!#2); color(44bp)=(pgftransparent!#2);
    color(54bp)=(pgftransparent!#3); color(62bp)=(pgftransparent!100);
    color(100bp)=(pgftransparent!100)}
  \pgfdeclarefading{#1}{\pgfuseshading{#1Alpha}}}
\upwardMaskG{GfacetFade}{0}{35}
\upwardMaskG{GsectionFade}{89}{93}
\upwardMaskG{GsixFade}{76}{85}
\pgfmathsetmacro{\sxG}{\axG-\bxG}
\pgfmathsetmacro{\syG}{\ayG-\byG}
\newcommand{\cDotsG}[4]{
  \foreach \riseG in {.09,.18,.27}
    \fill[#4] (#1,#2,{#3+\riseG}) circle[radius=.66pt];}
\begin{tikzpicture}[x={(\axG cm,\ayG cm)},y={(\bxG cm,\byG cm)},z={(0cm,\czG cm)},
    line join=round,line cap=round,font=\footnotesize]
  \coordinate (origin) at (0,0,0);
  \coordinate (aEnd) at (3.64,0,0);
  \coordinate (bEnd) at (0,3.64,0);
  \coordinate (cEnd) at (0,0,3.20);
  \coordinate (sixA) at (\sixSectionEnd,0,0);
  \coordinate (sixB) at (0,\sixSectionEnd,0);
  \coordinate (sixLeft) at (0,\sixSectionEnd,0);
  \fill[black!3.5] (origin)--(aEnd)--(bEnd)--cycle;
  \fill[overlay,black!1.6,path fading=GfacetFade,fading transform={yshift=-12bp}]
    (origin)--(aEnd)--(3.64,0,\paintHeightG)--(0,0,\paintHeightG)--cycle;
  \fill[overlay,black!2.1,path fading=GfacetFade,fading transform={yshift=-12bp}]
    (origin)--(bEnd)--(0,3.64,\paintHeightG)--(0,0,\paintHeightG)--cycle;
  \draw[black!63,line width=.55pt] (bEnd)--(origin)--(aEnd);
  \foreach \ord/\level in {8/3,7/2.80735492206,6/\sixSectionEnd,5/2.32192809489,4/2,3/1.58496250072}{
    \coordinate (mark\ord) at (0,\level,1.36);
    \ifnum\ord=6
      \begin{scope}[shift={(sixLeft)}]
        \begin{scope}[x={(\sxG cm,\syG cm)},y={(0cm,\czG cm)}]
          \fill[white,fill opacity=.84] \sixLowerPath --(0,0)--cycle;
          \fill[Gsheetfill,path fading=GsixFade] \sixUpperPath
            --(\sixSectionEnd,0)--(\sixSectionEnd,\paintHeightG)--(0,\paintHeightG)--cycle;
          \path[fill=gapfig,even odd rule]
            \sixUpperPath --(0,0)--cycle \sixLowerPath --(0,0)--cycle;
          \draw[black!36,densely dotted,line width=.48pt] (0,1)--(0,0)--(.33333333333,0);
          \draw[inkfig,line width=.68pt] (0,1)--(0,\edgeEndG)
            (\sixSectionEnd,0)--(\sixSectionEnd,\edgeEndG);
        \end{scope}
      \end{scope}
    \else
      \fill[Gsheetfill,path fading=GsectionFade]
        (0,\level,0)--(\level,0,0)--(\level,0,\paintHeightG)--(0,\level,\paintHeightG)--cycle;
      \draw[inkfig!54,line width=.40pt]
        (0,\level,0)--(0,\level,\edgeEndG) (\level,0,0)--(\level,0,\edgeEndG);
      \draw[inkfig!80,line width=.56pt] (0,\level,0)--(\level,0,0);
    \fi
    \cDotsG{0}{\level}{\edgeEndG}{inkfig!72}
    \cDotsG{\level}{0}{\edgeEndG}{inkfig!72}
  }
  \draw[black!42,dash pattern=on 2pt off 2pt,line width=.45pt]
    (1,0,0)--(0,1,0)--(0,1,\edgeEndG);
  \cDotsG{0}{1}{\edgeEndG}{black!38}
  \draw[inkfig,line width=.87pt] (origin)--(cEnd);
  \cDotsG{0}{0}{3.20}{inkfig}
  \draw[inkfig,line width=1.06pt] (1,0,0)--(1,0,\edgeEndG);
  \cDotsG{1}{0}{\edgeEndG}{inkfig}
  \fill[inkfig] (origin) circle[radius=1.6pt];
  \fill[inkfig] (1,0,0) circle[radius=1.55pt];
  \begin{scope}[shift={(sixLeft)}]
    \begin{scope}[x={(\sxG cm,\syG cm)},y={(0cm,\czG cm)}]
      \sixEdges{.92pt}
      \sixContacts{1.20pt}
    \end{scope}
  \end{scope}
  \foreach \level in {3.16992500144,3.32192809489,3.45943161864}{
    \fill[inkfig!84] (\level,0,0) circle[radius=.9pt];
    \fill[inkfig!84] (0,\level,0) circle[radius=.9pt];
  }
  \draw[black!72,line width=.38pt] (0,0,1)--++(-.075cm,0cm)
    node[left,text=black,fill=white,fill opacity=.78,text opacity=1,inner sep=.8pt]{\(1\)};
  \node[anchor=west,inner sep=2pt,font=\small] at (aEnd){\(a\)};
  \node[anchor=east,inner sep=2pt,font=\small] at (bEnd){\(b\)};
  \node[anchor=south,inner sep=2pt,font=\small] at (0,0,3.52){\(c\to+\infty\)};
  \node[below left,inner sep=2pt] at (origin){\(O\) (\(v=1\))};
  \draw[black!58,line width=.36pt] (1,0,0)--++(0cm,-.12cm)
    node[below,black,inner sep=1.5pt]{\(v=2\)};
  \draw[black!58,line width=.36pt] (sixA)--++(0cm,-.12cm)
    node[below,black,inner sep=1.5pt]{\(\log6\)};
  \draw[black!58,line width=.36pt] (sixB)--++(-.05cm,-.11cm)
    node[below left,black,inner sep=1.5pt]{\(\log6\)};
  \foreach \ord/\alt in {3/3.40,4/3.80,5/4.20,6/4.60,7/5.00,8/5.40}{
    \ifnum\ord=6
      \draw[lowfig,line width=.44pt] (-5.66cm,\alt cm)--(-5.45cm,\alt cm)--(mark\ord);
      \node[anchor=east,text=lowfig,inner sep=2pt] at (-5.66cm,\alt cm){\(v=6\)};
    \else
      \draw[black!49,line width=.32pt] (-5.66cm,\alt cm)--(-5.45cm,\alt cm)--(mark\ord);
      \node[anchor=east,inner sep=2pt] at (-5.66cm,\alt cm){\(v=\ord\)};
    \fi
  }
\end{tikzpicture}\par\vspace{1pt}
{\footnotesize \(v=6\)\quad}\sixKey
\caption{Sections \(a+b=\log v\) of \(G=\threeface\). For \(v=1,2\) the entropy functions form the vertical rays through \((0,0,0)\) and \((1,0,0)\), respectively. For \(v\ge3\), \(v\ne6\), the entire section is attainable. At \(v=6\), heights on or above the solid curve are attainable and those below the dashed curve are excluded (Figure~\ref{fig:sixfull}). Vertical dots indicate unbounded growth in \(c\). Dots on the other axes indicate higher orders.}\label{fig:G}
\end{figure}
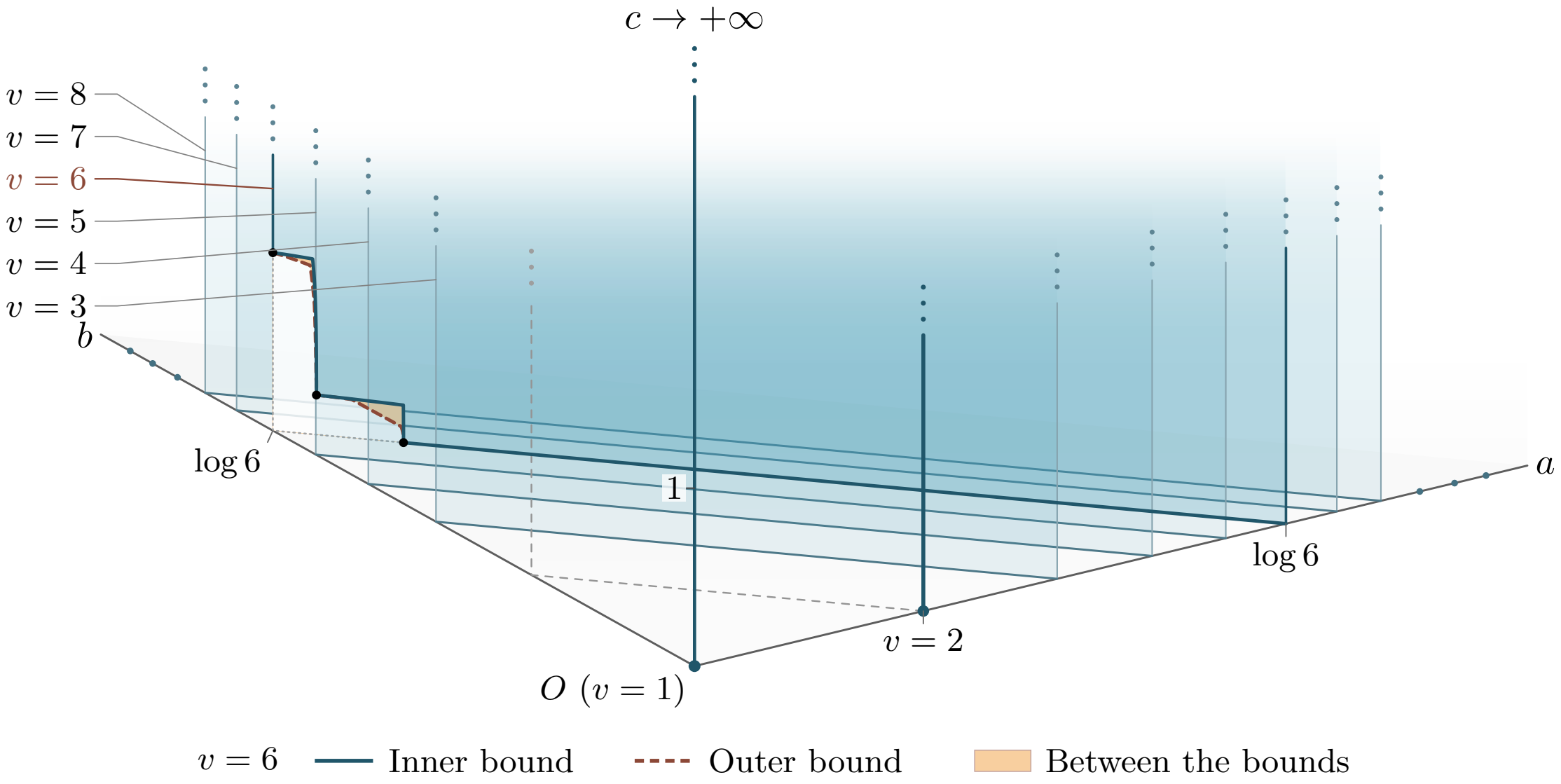

Figure~\ref{fig:G} shows how the sections fit together.
\begin{theorem}\label{thm:regular}
Let \(v\ge1\) be an integer other than six, and let \(\hh\) be a polymatroid with ray coordinates \((a,b,c)\) in the section \(a+b=\log v\) of \(\threeface\).
\begin{enumerate}[label=\textup{(\roman*)}]
\item If \(v\ge3\), then \(\hh\) is an entropy function.
\item If \(v=1\), then \(\hh=c\rr{\Uone}\) is an entropy function.
\item If \(v=2\), then \(\hh\) is an entropy function if and only if \(\hh=\rr{\Uhat}+c\rr{\Uone}\).
\end{enumerate}
\end{theorem}

For \(v\ge3\), \(v\ne6\), we use two orthogonal Latin squares so that their entries identify the cell. No such pair exists for \(v=2,6\) \cite{bsp,stinson}. We solve \eqref{eq:P} directly for \(v=2\). Section~\ref{sec:six} treats \(v=6\) by a different method.

\begin{proof}
In case~\textup{(i)}, choose orthogonal Latin squares \(L,K\) of order \(v\) \cite{bsp}. Let \(R,S,D\) be independent, with \(R,S\) uniform on \(I_v\) and \(D\) taking values modulo \(v\) with \(H(D)=a\). This is possible since \(0\le a\le\log v\). Set
\begin{equation}
 X_1=R,\quad X_2=S,\quad X_3=L(R,S)+D\pmod v,\quad X_4=(K(R,S),D).
 \label{eq:orthogonal}
\end{equation}
For fixed \(D\), the Latin square property of \(L\) makes each pair among \(X_1,X_2,X_3\) uniform. Given \(X_4\), both \(R\) and \(S\) are uniform by the Latin square property of \(K\), and \(X_3\) is uniform by orthogonality. Moreover, given \(X_4\), either \(R\) or \(S\) identifies the cell, as does \(X_3\) since \(X_3-D\) gives the entry of \(L\). This proves \eqref{eq:G}. The triple determines \(D\) and hence \(X_4\), so \(c=0\) and \(H(X_3\mid X_1,X_2)=a\). Independent randomness in \(X_4\) gives all larger \(c\).

In case~\textup{(ii)}, only \(X_4\) can vary. In case~\textup{(iii)}, the four arrays have rows \((i,i+d,i+e)\) modulo two. By \eqref{eq:P}, \(d,e,d+e\) are each uniform. Thus the array probabilities satisfy \(q_{00}+q_{01}=q_{00}+q_{10}=q_{00}+q_{11}=1/2\). Since they sum to one, all four equal \(1/4\). The triple is uniform on \(I_2^3\) and identifies the array, so \(a=1\), \(b=0\), and \(g_2(1)=0\).
\end{proof}
At \(v=3\), take \(L(i,j)=i+j\) and \(K(i,j)=i+2j\) modulo three. Varying \(H(D)\) gives the whole interval \(0\le a\le\log3\) at \(c=0\).

\section{Proper faces of \threefacetitle}\label{sec:faces}
The origin represents four constants, and Section~\ref{sec:pre} describes the three extreme rays. On the facet \(b=0\), \eqref{eq:values} gives \(H(X_3\mid X_1,X_2)=H(X_3)\), so the first three variables are mutually independent. By Theorem~\ref{thm:model} and the full cube \eqref{eq:fullcube}, the entropy functions on this facet are precisely \((\log v)\rr{\Uhat}+c\rr{\Uone}\) for positive integers \(v\) and \(c\ge0\).

For the other two facets, only \(v=6\) remains. On \(F_1\), all rows must lie on the graph of one Latin square. On \(F_2\), each row must identify its array.

\subsection{The face \texorpdfstring{\(\cone{\Utwo,\Uone}\)}{⟨U₂,₄, U⁴₁,₁⟩}}
\begin{theorem}\label{thm:F1}
A polymatroid on \(\cone{\Utwo,\Uone}\) is an entropy function if and only if it has the form
\[
 (\log v)\rr{\Utwo}+c\rr{\Uone},
 \qquad v\in\mathbb Z_{\ge1}\setminus\{2\},\quad c\ge0,
\]
with the additional condition \(c\ge1\) when \(v=6\).
\end{theorem}
\begin{proof}
It suffices by Theorem~\ref{thm:regular} to treat \(v=6\). Since \(a=0\), we have \(X_3=L(X_1,X_2)\). Uniformity of the three pair distributions makes \(L\) a Latin square. Each conditional array lists a transversal of \(L\), since every symbol occurs once in each column. Labeling the transversals by the values of \(X_4\) gives a \emph{multi-symbol Latin square} orthogonal to \(L\) in the terminology of Part~II.

Combine identical transversals into a single label and let \(\MM_L\) be the \emph{cell-by-transversal incidence matrix} of \(L\). Each projected pair determines a cell and conversely, so \eqref{eq:P} reduces to
\begin{equation}
 \MM_L\qq=\tfrac16\one_{36},\qquad \qq\ge0.
 \label{eq:fullpack}
\end{equation}
Here \(\one_{36}\) is the all-ones vector. Since \(C(\qq)=H(\qq)-\log6\), we seek the least entropy of a transversal label.

The vector \(\mathbf x=6\qq\) is a \emph{fractional transversal cover}, satisfying \(\MM_L\mathbf x=\one\) and \(\mathbf x\ge0\). Relabeling rows, columns, and symbols or permuting their roles merely permutes the rows and columns of \(\MM_L\). We therefore need only one representative of each \emph{main class} under these operations. Of the twelve classes of order six, only one admits a cover (Appendix~\ref{app:finite}).
\begin{table}[htbp]
\centering\small
\caption{Vertices of the fractional transversal-cover polytope for the unique feasible main class of order six.}\label{tab:vertices}
\begin{tabular}{@{}lrr@{}}
\toprule Positive coordinates of \(\mathbf x\) & Vertices & \(\sum_T x_T^2\)\\
\midrule
\((1/2)^{(12)}\) &22&\(3\)\\
\((2/3)^{(3)},(1/3)^{(12)}\)&40&\(8/3\)\\
\(2/3,(1/3)^{(16)}\)&24&\(20/9\)\\
\(3/4,(1/2)^{(5)},(1/4)^{(11)}\)&24&\(5/2\)\\
\bottomrule
\end{tabular}
\end{table}
By Table~\ref{tab:vertices} and convexity, \(\sum_T x_T^2\le3\). Thus \(\sum_T q_T^2\le1/12\), and Jensen's inequality gives
\begin{equation}
 H(\qq)\ge-\log\sum_T q_T^2\ge\log12 .
 \label{eq:packmin}
\end{equation}
Each vertex in the first row of Table~\ref{tab:vertices} attains equality. Hence \(g_6(0)=\log12-\log6=1\). Equality in Jensen's inequality forces all positive weights to be equal, so every minimizer uses twelve equiprobable transversals, two through each cell.
\end{proof}

\subsection{The face \texorpdfstring{\(\cone{\Uhat,\Utwo}\)}{⟨Û⁴₃,₅, U₂,₄⟩}}
On \(F_2\), the triple determines \(X_4\). At order six, place each label of \(X_4\) in the six cells of \(I_6^3\) given by its conditional array. This yields a \emph{partial Latin cube of the second kind}. Each occupied cell carries one label, each label occurs once in every coordinate layer, and the label weights along each coordinate line sum to \(1/6\).

Here \(a=H(\qq)-\log6\), since \(C(\qq)=0\). The following lower bound on \(H(\qq)\) uses only \eqref{eq:P} and thus applies to the entire section.

\begin{lemma}[Majorization at order six]\label{lem:major}
Every distribution \(\qq\in\Pcal_6\) satisfies
\begin{equation}
 \qq\preceq\uu=\big((1/6)^{(4)},(1/12)^{(4)},0,\ldots,0\big),
 \qquad H(\qq)\ge \log6+\tfrac13 .
 \label{eq:major}
\end{equation}
\end{lemma}
\begin{proof}
Arrange the weights in nonincreasing order. By \eqref{eq:P}, each weight is at most \(1/6\), and two arrays of weight greater than \(1/12\) cannot share a projected pair. Six arrays disjoint in all three pair projections would give a \(\VOA(U_{2,4},6)\) upon adjoining their labels as a fourth column. This is impossible by the nonexistence of orthogonal Latin squares of order six \cite{stinson}. Hence at most five weights exceed \(1/12\).

The key is to bound the sum of the five largest weights by \(3/4\). If the fifth is at most \(1/12\), this follows from \(4/6+1/12=3/4\). Otherwise the five arrays have disjoint pair projections. In columns \(1,2\) they miss exactly one pair per row and per column of \(I_6^2\). The missing pairs thus form the graph of a permutation \(\pi\). Let \(\sigma,\tau\) be the corresponding permutations for columns \(1,3\) and \(2,3\).

If \(\sigma=\tau\circ\pi\), the triples \((x,\pi(x),\sigma(x))\) would form a sixth disjoint array. Choose \(x\) with \(\sigma(x)\ne\tau(\pi(x))\). The three missing pairs
\[
 (x,\pi(x))_{12},\qquad (x,\sigma(x))_{13},\qquad
 (\pi(x),\tau(\pi(x)))_{23}
\]
cannot occur together in one array. The first two force the row \((x,\pi(x),\sigma(x))\), which precludes the third pair. In the sum of the three pair-cover equations, the five largest weights contribute nothing and every other weight occurs at most twice. The remaining mass is therefore at least \((3/6)/2=1/4\).

The first four partial sums are bounded by \(k/6\) for \(k=1,\ldots,4\), the fifth by \(3/4\), and each subsequent weight by \(1/12\). These bounds and the total mass give \(\qq\preceq\uu\). Equation~\eqref{eq:schur} yields \(H(\qq)\ge H(\uu)=\log6+1/3\).
\end{proof}

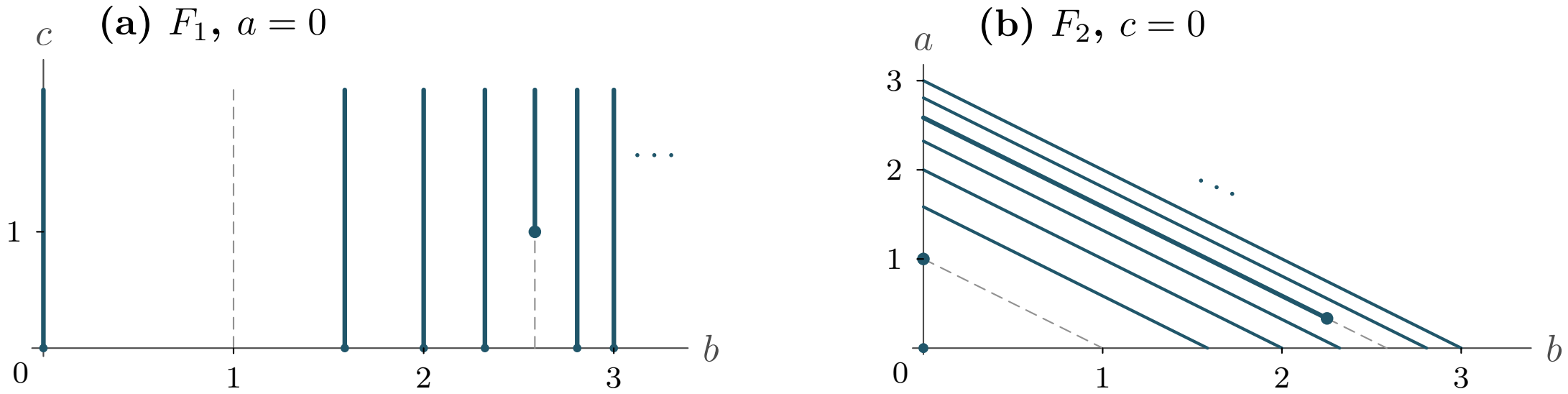
\begin{figure}[htbp]
\centering
\begin{tikzpicture}[font=\small,line cap=round,line join=round]
\begin{scope}[x=1.75cm,y=1.07cm]
\node[anchor=west,font=\small\bfseries] at (.21,2.78){(a) \(F_1\), \(a=0\)};
\draw[black!70] (-.06,0)--(3.39,0) node[right]{$b$};
\draw[black!70] (0,-.07)--(0,2.48) node[above]{$c$};
\foreach \v in {1,3,4,5,7,8}{\pgfmathsetmacro{\p}{ln(\v)/ln(2)}
 \draw[inkfig,very thick] (\p,0)--(\p,2.22);\fill[inkfig] (\p,0) circle(1.1pt);}
\draw[black!43,densely dashed] (1,0)--(1,2.22);
\draw[black!43,densely dashed] (2.584963,0)--(2.584963,1);
\draw[inkfig,very thick] (2.584963,1)--(2.584963,2.22);
\fill[inkfig] (2.584963,1) circle(1.65pt);
\foreach \p/\s in {1/1,2/2,3/3}{\draw (\p,0)--(\p,-.045) node[below,font=\scriptsize]{$\s$};}
\draw (0,1)--(-.035,1) node[left,font=\scriptsize]{$1$};
\node[below left,font=\scriptsize] at (0,0){$0$};
\node[inkfig] at (3.23,1.65){$\cdots$};
\end{scope}
\begin{scope}[shift={(8.1cm,0cm)},x=1.65cm,y=.82cm]
\node[anchor=west,font=\small\bfseries] at (.22,3.61){(b) \(F_2\), \(c=0\)};
\draw[black!70] (-.06,0)--(3.39,0) node[right]{$b$};
\draw[black!70] (0,-.07)--(0,3.18) node[above]{$a$};
\foreach \v in {3,4,5,7,8}{\pgfmathsetmacro{\p}{ln(\v)/ln(2)}
 \draw[inkfig,thick] (0,\p)--(\p,0);}
\draw[black!43,densely dashed] (0,1)--(1,0);
\fill[inkfig] (0,1) circle(1.65pt);
\draw[inkfig,very thick] (0,2.584963)--(2.251630,.333333);
\draw[black!43,densely dashed] (2.251630,.333333)--(2.584963,0);
\fill[inkfig] (2.251630,.333333) circle(1.65pt);
\fill[inkfig] (0,0) circle(1.3pt);
\foreach \p in {1,2,3}{\draw (\p,0)--(\p,-.055) node[below,font=\scriptsize]{$\p$};}
\foreach \p in {1,2,3}{\draw (0,\p)--(-.035,\p) node[left,font=\scriptsize]{$\p$};}
\node[below left,font=\scriptsize] at (0,0){$0$};
\node[inkfig,rotate=-23] at (1.65,1.78){$\cdots$};
\end{scope}
\end{tikzpicture}
\caption{Entropy functions on \(F_1\) and \(F_2\) are shown in solid lines and filled circles. At \(v=6\), the ray in (a) starts at \(c=1\) and the segment in (b) ends at \(a=1/3\). Dots indicate higher orders.}\label{fig:facets}
\end{figure}

\begin{theorem}\label{thm:F2}
The polymatroid \(a\rr{\Uhat}+b\rr{\Utwo}\) on \(\cone{\Uhat,\Utwo}\) is an entropy function if and only if \(a+b=\log v\) for a positive integer \(v\) satisfying one of the following conditions.
\begin{enumerate}[label=\textup{(\roman*)}]
\item \(v\notin\{2,6\}\).
\item \(v=2\) and \(a=1\).
\item \(v=6\) and \(a\ge1/3\).
\end{enumerate}
\end{theorem}
\begin{proof}
Theorem~\ref{thm:regular} settles \(v\ne6\). At \(v=6\), \(c=0\) requires \(C(\qq)=0\), so Lemma~\ref{lem:major} gives \(a=H(\qq)-\log6\ge1/3\).

In the left half of Table~\ref{tab:twoarrays}, each pair of permutations specifies the rows \((i,\pi(i),\sigma(i))\), \(i\in I_6\). For each projected pair the weight numerators sum to two, as required by \eqref{eq:P}. The 48 triples are distinct, so each identifies its array. Hence \(C(\qq)=0\) and \(A(\qq)=H(\uu)-\log6=1/3\).
\begin{table}[htbp]
\centering\small
\caption{Array laws for \((a,c)=(1/3,0)\) and \((1/9,2/9)\). Permutations are in one-line notation.}\label{tab:twoarrays}
\begin{tabular}{@{}ccc@{\qquad\qquad}ccc@{}}
\toprule\multicolumn{3}{c}{\(a=1/3\)}&\multicolumn{3}{c}{\(a=1/9\)}\\
\cmidrule(r){1-3}\cmidrule(l){4-6}
\(\pi\)&\(\sigma\)&\(12q\)&\(\pi\)&\(\sigma\)&\(12q\)\\\midrule
\texttt{012354}&\texttt{230541}&1&\texttt{012345}&\texttt{012345}&1\\
\texttt{012354}&\texttt{325014}&1&\texttt{012345}&\texttt{102345}&1\\
\texttt{103245}&\texttt{230541}&1&\texttt{103254}&\texttt{014523}&1\\
\texttt{103245}&\texttt{325014}&1&\texttt{103254}&\texttt{104523}&1\\
\texttt{250431}&\texttt{104235}&2&\texttt{240531}&\texttt{325014}&2\\
\texttt{345012}&\texttt{452103}&2&\texttt{425103}&\texttt{541230}&2\\
\texttt{421503}&\texttt{041352}&2&\texttt{354012}&\texttt{230451}&2\\
\texttt{534120}&\texttt{513420}&2&\texttt{531420}&\texttt{453102}&2\\
\bottomrule
\end{tabular}
\end{table}
Adding two modulo six to every third coordinate gives a second copy whose triples are disjoint from the first. Use an independent Bernoulli variable \(D\) to choose the copy and include \(D\) in the label. The pair \((X_1,X_2)\) is independent of \(D\), and the triple identifies both copy and array. Thus \(c=0\) and \(a=1/3+H(D)\), covering \([1/3,1]\) as \(H(D)\) varies from \(0\) to \(2/3\).

For the interval \(1\le a\le\log6\) established in Part~II \cite{part2}, interpolate between the uniform law on the twelve difference pairs in Appendix~\ref{app:arrays} and the uniform law on all 36 pairs. Equation~\eqref{eq:P} holds throughout, and each triple determines its differences. Thus \(c=0\) while \(a=H(\qq)-\log6\) varies continuously from \(1\) to \(\log6\).
\end{proof}
\begin{corollary}
Theorems~\ref{thm:F1} and~\ref{thm:F2}, together with Parts~I and~II \cite{part1,part2}, characterize the entropy functions on all 59 symmetry types of two-dimensional faces of \(\Gamma_4\).
\end{corollary}
Figure~\ref{fig:facets} shows both facets.

\section{The section \texorpdfstring{\(a+b=\log6\)}{a+b=log 6}}\label{sec:six}
By \eqref{eq:AC} and Lemma~\ref{lem:major}, every array law at order six satisfies \(A(\qq)+C(\qq)\ge1/3\). Thus
\begin{equation}
 g_6(a)\ge\max\{0,\tfrac13-a\}.
 \label{eq:outer}
\end{equation}
To see that \(g_6(a)\le1\) throughout the section, start from \(a=0,c=1\) in Theorem~\ref{thm:F1}, where \(X_3=L(X_1,X_2)\). For an independent shift \(D\) modulo six with \(H(D)=a\), replace \(X_3\) by \(X_3+D\) and \(X_4\) by \((X_4,D)\). This preserves the pair-cover equations and gives the prescribed \(a\). The new triple reveals \(D\), so \(c\) remains one.

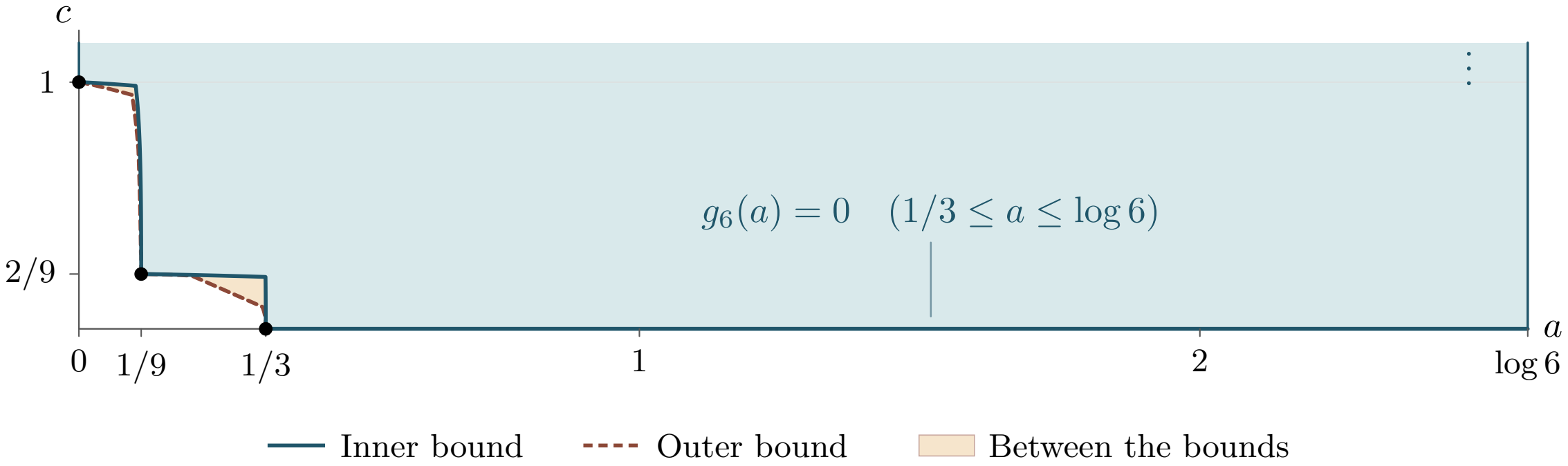
\begin{figure}[!htb]
\centering
\begin{tikzpicture}[x=5.36cm,y=2.36cm,font=\small,line cap=round,line join=round]
  \sixRegion{\sixSectionEnd}{1.16}
  \draw[black!13,line width=.3pt] (0,1)--(\sixSectionEnd,1);
  \draw[black!65,line width=.45pt] (0,1.21)--(0,0)--(\sixSectionEnd,0);
  \draw[inkfig,line width=.65pt] (0,1)--(0,1.16)
      (\sixSectionEnd,0)--(\sixSectionEnd,1.16);
  \sixEdges{1.05pt}
  \foreach \ax/\lbl in {0/0,.11111111111/{1/9},.33333333333/{1/3},1/1,2/2,\sixSectionEnd/{\log 6}}
    \draw[black!65] (\ax,0)--++(0,-.030) node[below,black,font=\footnotesize] {\(\lbl\)};
  \foreach \cy/\lbl in {.22222222222/{2/9},1/1}
    \draw[black!65] (0,\cy)--++(-.016,0) node[left,black,font=\footnotesize] {\(\lbl\)};
  \node[above left,inner sep=2pt] at (0,1.21){\(c\)};
  \node[right,inner sep=4pt] at (\sixSectionEnd,0){\(a\)};
  \node[text=inkfig] at (1.52,.47){\(g_6(a)=0\quad(1/3\le a\le\log 6)\)};
  \draw[inkfig!62,line width=.48pt] (1.52,.35)--(1.52,.050);
  \node[text=inkfig,inner sep=0pt] at (2.48,1.10){\(\vdots\)};
  \sixContacts{1.85pt}
\end{tikzpicture}\par\vspace{2pt}
\sixKey
\caption{The section \(a+b=\log6\). Heights on or above the solid curve are attainable, and heights below the dashed curve are excluded. The blue region extends upward without bound. The marked values of \(a\) are \(0,1/9,1/3\). Theorem~\ref{thm:local} determines the boundary near each of them.}\label{fig:sixfull}
\end{figure}

Theorems~\ref{thm:F1} and~\ref{thm:F2} give
\begin{equation}
 g_6(0)=1,\qquad g_6(a)=0\quad(1/3\le a\le\log6).
 \label{eq:endpoints}
\end{equation}
Within \(0<a<1/3\), the boundary meets the line \(c=1/3-a\) only once (Figure~\ref{fig:sixfull}).

\subsection{The boundary at \texorpdfstring{\(a=1/9\)}{a=1/9}}
\begin{theorem}\label{thm:middle}
For \(0\le a\le1/3\), the equality \(g_6(a)=1/3-a\) holds if and only if \(a=1/9\) or \(a=1/3\). In particular, \(g_6(1/9)=2/9\).
\end{theorem}
\begin{proof}
A cell \((X_1,X_2)\) is \emph{deterministic} or \emph{binary} if it allows one or two values of \(X_3\), respectively. The right half of Table~\ref{tab:twoarrays} satisfies \eqref{eq:P} with weights \(\uu\) up to permutation. Of the 36 equiprobable cells, 32 are deterministic and four are binary with equiprobable symbols. Hence \(A=4/36=1/9\) and \(C=H(\uu)-\log6-A=2/9\), attaining \eqref{eq:outer}. Theorem~\ref{thm:F2} gives equality at \(a=1/3\).

Conversely, equality requires \(H(\qq)=H(\uu)\). By strict Schur-concavity, such an \emph{equality law} has four weights of \(1/6\) and four of \(1/12\). Each cell is covered once at weight \(1/6\) or twice at weight \(1/12\), so \(36A\) counts the binary cells. Appendix~\ref{app:finite} gives \(36A\in\{0,4,12\}\). Zero would imply \(C=1/3\) at \(a=0\), contradicting Theorem~\ref{thm:F1}.
\end{proof}

We now bound the gap \(g_6(a)-(1/3-a)\) in terms of the distance from \(a\) to \(\{1/9,1/3\}\). Put \(f(x)=h_2(x)+x\log5\). For \(0\le a\le1/3\), let \(\tau\in[0,1/12]\) be the unique solution of \(f(\tau)=\min\{|a-1/9|,|a-1/3|\}\). Then
\begin{equation}
 g_6(a)\ \ge\ \tfrac13-a+\frac{\tau}{4\ln 2}.
 \label{eq:stability}
\end{equation}
To see this, order a minimizing law \(\qq\) by decreasing weight and assign the entries of \(\uu\) to the same labels in that order. Put \(D_k=\sum_{i=1}^k(u_i-q_i)\ge0\) and let \(\delta=\frac12\|\qq-\uu\|_1\) be the \emph{total variation distance}. The first four weights satisfy \(q_i\le u_i\). Among the next four, any excesses \(q_i-u_i>0\) occur consecutively starting at \(i=5\), since \(q_i\) is nonincreasing and \(u_i=1/12\) throughout this range. If \(k\) is the last such index, their sum is \(D_4-D_k\le D_4\). The tail has mass \(D_8\). Thus the total positive excess is \(\delta\le D_4+D_8\).

Summation by parts gives \(\sum_iq_i(u_i-q_i)\ge0\), since \(D_k\ge0\) by Lemma~\ref{lem:major}. Hence
\[
 \|\uu\|_2^2-\|\qq\|_2^2
 \ge\sum_i u_i(u_i-q_i)=(D_4+D_8)/12 .
\]
Applying majorization to the concave function \(-x\log x+3x^2/\ln2\) on \([0,1/6]\) now gives
\[
 g_6(a)-(1/3-a)=H(\qq)-H(\uu)\ge\frac{3}{\ln2}\bigl(\|\uu\|_2^2-\|\qq\|_2^2\bigr)\ge\frac{\delta}{4\ln2}.
\]

It remains to prove \(\tau\le\delta\). Assume \(\delta<1/12\), since otherwise this is immediate. Each pair sum under the reassigned \(\uu\) is a multiple of \(1/12\) within distance \(\delta\) of \(1/6\). Hence \(\uu\) is feasible and \(A(\uu)\in\{1/9,1/3\}\).

Since \(\BB/6\) is column-stochastic, the triple laws differ by at most \(\delta\) in total variation. They have the same uniform cell distribution. Couple the third symbols within each cell to minimize disagreement. The overall error probability equals the total variation distance between the triple laws. Given either symbol, the other is specified by the error indicator and, on error, one of five alternatives. The chain rule in both directions gives \(|a-A(\uu)|\le f(\delta)\). Since \(f\) increases on \([0,1/12]\), this proves \eqref{eq:stability}.

\subsection{Bounds for \texorpdfstring{\(0<a<1/9\)}{0<a<1/9}}
We construct two curves, one starting at \((0,1)\) and the other ending at \((1/9,2/9)\). Write \(\varphi(x)=x\log x\) with \(\varphi(0)=0\). For \(0\le x,t\le1\), put
\[
\begin{aligned}
 A_0(x)&=\tfrac23 h_2(x/2),&
 C_0(x)&=1+\tfrac13 h_2(x)-A_0(x),\\
 A_L(t)&=\tfrac19 h_2(t/2),&
 C_L(t)&=1-A_L(t)-\frac{\varphi(1+t)+2\varphi(1-t)+\varphi(t)}3 .
\end{aligned}
\]
\begin{proposition}\label{prop:leftupper}
For \(0\le a\le1/9\), let \(x,t\in[0,1]\) be the unique solutions of \(A_0(x)=A_L(t)=a\). Then
\begin{equation}
 g_6(a)\le\min\{C_0(x),C_L(t)\}.
 \label{eq:leftupper}
\end{equation}
\end{proposition}
\begin{proof}
Start with the twelve equiprobable transversals of the Latin square \(L\) in Table~\ref{tab:originarrays}. Write each array as \((\pi,\sigma)\), where \(\sigma(i)=L(i,\pi(i))\). Form four new arrays by interchanging the third columns within each pair of arrays whose second columns are given below.
\[
 (\texttt{014352},\texttt{102435}),\qquad
 (\texttt{420513},\texttt{531204}).
\]
Transfer mass \(x/12\) from each of the four transversals to its new array. In each projection, the exchanges preserve the multiset of pairs across the four arrays. The 24 affected cells are distinct and each new triple lies outside the graph of \(L\), as one can check from Table~\ref{tab:originarrays}. Thus \eqref{eq:P} is preserved. The symbol probabilities are \(1-x/2,x/2\) in the affected cells and the other twelve cells remain deterministic. Splitting four weights increases label entropy by \(h_2(x)/3\). This gives \((A_0(x),C_0(x))\) for every \(0\le x\le1\).

In the first family of Table~\ref{tab:families}, the numerators \(12q_{\TT}\) are \(1+t,1-t,t\) with multiplicities \(4,8,4\). The third symbol is fixed in 32 cells and has probabilities \(1-t/2,t/2\) in the other four. Averaging and using \eqref{eq:AC} gives \((A_L(t),C_L(t))\).
\end{proof}

The exchanges improve on mixing the two laws in Table~\ref{tab:originarrays}. Their triple supports are disjoint, so mixing with probabilities \(1-\lambda,\lambda\) gives \(a=h_2(\lambda)+\lambda\) and \(c=1-\lambda\). For \(0<a\le1/9\), we have \(\lambda\le a<1/2\). Strict concavity gives \(h_2(\lambda)<a=A_0(x)<h_2(x/3)\), hence \(\lambda<x/3\). Every new triple identifies its array and each original triple has at most two labels. Thus \(C_0(x)\le1-x/3<1-\lambda\).

To obtain a lower bound, we first show that the most probable symbols form a Latin square and then bound the mass outside its transversals. Put \(\eta(x)=-\varphi(x)\) and take the inverses of \(h_2\) and \(f\) on \([0,1/2]\) and \([0,1/3]\), respectively. Define
\begin{align}
 r_-&=f^{-1}(a),\qquad r_+=\tfrac23 h_2^{-1}(9a),\notag\\
 \psi(r)&=\min\{1-r,\,4/3-3r,\,7/3-7r\},\qquad
 \Phi_a(r)=\psi(r)-r+\eta(r)-a .
 \label{eq:leftlowerdef}
\end{align}
\begin{proposition}\label{prop:leftlower}
For \(0<a<1/9\),
\begin{equation}
 g_6(a)\ge\min\{\Phi_a(r_-),\Phi_a(r_+)\}.
 \label{eq:leftlower}
\end{equation}
\end{proposition}
\begin{proof}
Fix \(\qq\in\Pcal_6\) with \(A(\qq)=a\). Put \(p_{ijk}=36\Pr(Y=(i,j,k))\). Uniformity of each pair gives line sums one in every direction and \(\sum_{ijk}\eta(p_{ijk})=36a\).

\emph{The modal square.}
Fix a cell \((i,j)\) and write \(p_k=p_{ijk}\). In layer \(k\), the rest of row \(i\) and the rest of column \(j\) each have mass \(1-p_k\) and contribute at least \(\eta(1-p_k)\). The remaining \(5\times5\) block has mass \(4+p_k\) with entries in \([0,1]\). By concavity its contribution is at least \(\eta(p_k)\), obtained by concentrating the mass in four ones and one entry \(p_k\). Including the cell itself gives
\begin{equation}
 36a\ge 2\sum_k \bigl(\eta(p_k)+\eta(1-p_k)\bigr)=2\sum_k h_2(p_k).
 \label{eq:modal}
\end{equation}
If all \(p_k\le1/2\), then \(h_2(p_k)\ge2p_k\), contradicting \(36a<4\). Thus each cell has a unique symbol of probability greater than \(1/2\). The line sums exclude repetitions in a row or column, so these symbols form a Latin square \(L\), the \emph{modal square}.

\emph{Mass outside the transversals.}
Let \(e_{ij}=1-p_{ij,L(i,j)}\), \(e=\frac1{36}\sum_{ij}e_{ij}\), and \(b_0=h_2^{-1}(9a)\). Since \(\sum_{k\ne L(i,j)}h_2(p_k)\ge h_2(e_{ij})\), \eqref{eq:modal} gives \(36a\ge4h_2(e_{ij})\), so \(e_{ij}\le b_0\). The cell entropy is at least \(h_2(e_{ij})\ge e_{ij}h_2(b_0)/b_0\) by concavity. Averaging yields \(e\le b_0/9\).

Let \(r\) be the probability of choosing a nontransversal. Such an array has at least one row outside the graph of \(L\), so \(e\le r\le6e\le r_+<1/3\). Given the cell, the error indicator and at most five alternatives specify \(X_3\). Thus \(a\le f(e)\le f(r)\), giving \(r\ge r_-\).

\emph{Label entropy.}
Every nontransversal has weight at most \(r/3\). Indeed, take one of its rows \((i,j,k)\) with \(k\ne L(i,j)=\ell\). An array covering two projected pairs of \((i,j,\ell)\) covers all three. Remove these arrays from the three pair-cover equations. The remaining classes are disjoint, have equal mass, and contain no transversal. The chosen array lies in one of them, proving the claim. Thus the conditional label entropy among nontransversals is at least \(\log3\).

On transversals set \(x_T=6q_T\). Then \(\MM_L\mathbf x\le\one\) and \(\sum_Tx_T=6(1-r)>4\). The packing bound \eqref{eq:packingcertificate} gives \(\sum_T\eta(x_T)/6\ge\psi(r)\). Adding the two contributions yields
\[
 H(\qq)\ge (1-r)\log6+\psi(r)+\eta(r)+r\log3 .
\]
Thus \(C(\qq)\ge\Phi_a(r)\). By concavity, \(\Phi_a\) attains its minimum on \([r_-,r_+]\) at an endpoint.
\end{proof}

\subsection{Bounds for \texorpdfstring{\(1/9<a<1/3\)}{1/9<a<1/3}}
The next two curves start at \((1/9,2/9)\) and \((1/3,0)\), respectively. Their coordinates are
\begin{align}
 C_R(t)&=\frac{\varphi(2-2t)-\varphi(1-2t)}9,\notag\\
 A_R(t)&=1-C_R(t)-\frac{4\varphi(2-t)+2\varphi(1-2t)+8\varphi(t)}{12},
 \quad 0\le t\le1/2, \label{eq:rightone}\\
 A_E(\theta)&=\frac{1+2h_2((1+\theta)/2)}9,\notag\\
 C_E(\theta)&=1-A_E(\theta)
 -\frac{\varphi(1-\theta)+\varphi(2-\theta)+2\varphi(\theta)}3,
 \quad 0\le\theta\le1. \label{eq:righttwo}
\end{align}
\begin{proposition}\label{prop:rightupper}
For \(1/9\le a\le1/3\), let \(t\in[0,1/16]\) and \(\theta\in[0,1]\) be the unique parameters satisfying \(A_R(t)=A_E(\theta)=a\). Then
\begin{equation}
 g_6(a)\le\min\{C_R(t),C_E(\theta)\}.
 \label{eq:rightupper}
\end{equation}
In particular, \(g_6(a)<2/9\) throughout \(1/9<a\le1/3\).
\end{proposition}
\begin{proof}
Appendix~\ref{app:arrays} verifies \eqref{eq:P} for both families. In the second family of Table~\ref{tab:families}, the numerators \(12q_{\TT}\) are \(2-t,1-2t,1,t\) with multiplicities \(4,2,2,8\). Two pairs of labels, each with weights \((1-2t)/12\) and \(1/12\), share four triples per pair. All other triples identify their labels. These eight shared triples give \(C_R(t)\) in \eqref{eq:rightone}, and \(A_R(t)=H(\qq)-\log6-C_R(t)\). Differentiation gives
\[
 C_R'(t)=\tfrac29\log\frac{1-2t}{2-2t}<0,\qquad
 A_R'(t)=\tfrac19\log\frac{(2-t)^3(1-2t)(2-2t)^2}{t^6}>0
 \quad(0<t\le1/16).
\]
Since \(A_R(0)=1/9\) and \(A_R(1/16)>0.3708>1/3\), the required \(t\) exists and is unique. For \(t>0\), \(C_R(t)<C_R(0)=2/9\).

In the third family, \(12q_{\TT}\) takes values \(1-\theta,2-\theta,\theta\) with multiplicities \(4,4,8\). Of the 36 cells, 24 are deterministic, four have two equiprobable symbols, and eight have probabilities \((1\pm\theta)/2\). Averaging gives \(A_E(\theta)\) in \eqref{eq:righttwo}, which decreases strictly from \(1/3\) to \(1/9\). Subtracting \(A_E(\theta)\) from \(H(\qq)-\log6\) gives \(C_E(\theta)\).
\end{proof}

To bound \(g_6\) from below, consider the excess entropy \(\eps=H(\qq)-H(\uu)\) and the mass \(r\) outside the eight most probable labels. Put \(u=1/12\). If \(\eps<u\), assigning weights \(2u\) to the first four labels and \(u\) to the next four gives a feasible equality law (Appendix~\ref{app:local}). We call this operation \emph{rounding}. By Theorem~\ref{thm:middle}, the rounded law has \(A=1/9\) (a \emph{middle configuration}) or \(A=1/3\) (an \emph{endpoint configuration}).

Define
\begin{align}
 F(x,y)&=\eta(x)+\eta(y)-\eta(x+y),\qquad f_1(r)=u h_2(r/u)+r,\notag\\
 J(d)&=\tfrac23\min\{F(u-d,u)+2u,\ F(u+d/2,u-d/2)+2u-d\},\notag\\
 B_E(r)&=\tfrac16\{1+h_2(1/2-6r)\},\qquad B_M(r)=B_E(r)/3 .
 \label{eq:J}
\end{align}
For \(\eps<u\), Appendix~\ref{app:local} gives \(\eps\ge f_1(r)\). If \(\qq\) rounds to a middle configuration, then \(C(\qq)\ge J(r/2)\) and \(A(\qq)\ge B_M(r)\). If it rounds to an endpoint configuration, then \(A(\qq)\ge B_E(r)\). Taking the inverse of \(f_1\) on \([0,u/2]\), put
\begin{equation}
 r_* = f_1^{-1}(u),\qquad a_M=\tfrac5{12}-J(r_*/2),\qquad a_E=B_E(r_*).
 \label{eq:switch}
\end{equation}
Numerically, \(r_*\simeq0.01892435\), \(a_M\simeq0.20102661\), and \(a_E\simeq0.32707883\).

\begin{figure}[htbp]
\centering
\begin{tikzpicture}[line join=round,line cap=round,font=\small]
\node[anchor=west,font=\small\bfseries] at (-.10,4.04){(a) \(0\le a\le1/9\)};
\node[anchor=west,font=\small\bfseries] at (8.15,4.04){(b) \(1/9\le a\le1/3\)};
\begin{scope}[x=56.7cm,y=3.27cm]
  \begin{scope}
    \clip (0,-.004) rectangle (.11111111111,1.06);
    \sixRegion{.11111111111}{1.06}
    \foreach \cy in {.22222222222,.5,1}
      \draw[black!13,line width=.25pt] (0,\cy)--(.11111111111,\cy);
    \sixEdges{1.05pt}
  \end{scope}
  \draw[black!65] (0,1.10)--(0,0)--(.112,0);
  \foreach \ax/\lbl in {0/0,.05/{.05},.10/{.10},.11111111111/{1/9}}
    \draw[black!65] (\ax,0)--++(0,-.016) node[below,black,font=\scriptsize]{\(\lbl\)};
  \foreach \cy/\lbl in {0/0,.22222222222/{2/9},.5/{0.5},1/1}
    \draw[black!65] (0,\cy)--++(-.0008,0) node[left,black,font=\scriptsize]{\(\lbl\)};
  \node[left,inner sep=3pt] at (0,1.09){\(c\)};
  \node[right,inner sep=2pt] at (.112,0){\(a\)};
  \fill (0,1) circle[radius=1.55pt];
  \fill (.11111111111,.22222222222) circle[radius=1.55pt];
\end{scope}
\sixExactInset
\begin{scope}[shift={(8.25cm,0cm)},x=28.35cm,y=13.86cm]
\begin{scope}[shift={(-.11111111111,0)}]
  \begin{scope}
    \clip (.11111111111,-.001) rectangle (.33333333333,.25);
    \sixRegion{.33333333333}{.25}
    \foreach \cy in {.1,.22222222222}
      \draw[black!13,line width=.25pt] (.11111111111,\cy)--(.33333333333,\cy);
    \sixEdges{1.05pt}
  \end{scope}
  \draw[black!65] (.11111111111,.259)--(.11111111111,0)--(.335,0);
  \foreach \ax/\lbl in {.11111111111/{1/9},.20/{.20},.25/{.25},.33333333333/{1/3}}
    \draw[black!65] (\ax,0)--++(0,-.004) node[below,black,font=\scriptsize]{\(\lbl\)};
  \foreach \cy/\lbl in {0/0,.1/{0.1},.22222222222/{2/9}}
    \draw[black!65] (.11111111111,\cy)--++(-.0016,0) node[left,black,font=\scriptsize]{\(\lbl\)};
  \node[left,inner sep=3pt] at (.11111111111,.257){\(c\)};
  \node[right,inner sep=2pt] at (.335,0){\(a\)};
  \fill (.11111111111,.22222222222) circle[radius=1.55pt];
  \fill (.33333333333,0) circle[radius=1.55pt];
\end{scope}
\end{scope}
\end{tikzpicture}
\caption{Bounds on \(g_6\). The solid curves give \eqref{eq:leftupper} and \eqref{eq:rightupper}. The dashed curves give the strongest applicable lower bound from \eqref{eq:stability}, \eqref{eq:leftlower}, \eqref{eq:rightlower}, \eqref{eq:leftcontact} and \eqref{eq:strongleft}. The inset in (a) shows the exact boundary in \eqref{eq:locL}, with horizontal coordinate \(10^6(1/9-a)\).}\label{fig:order6}
\end{figure}
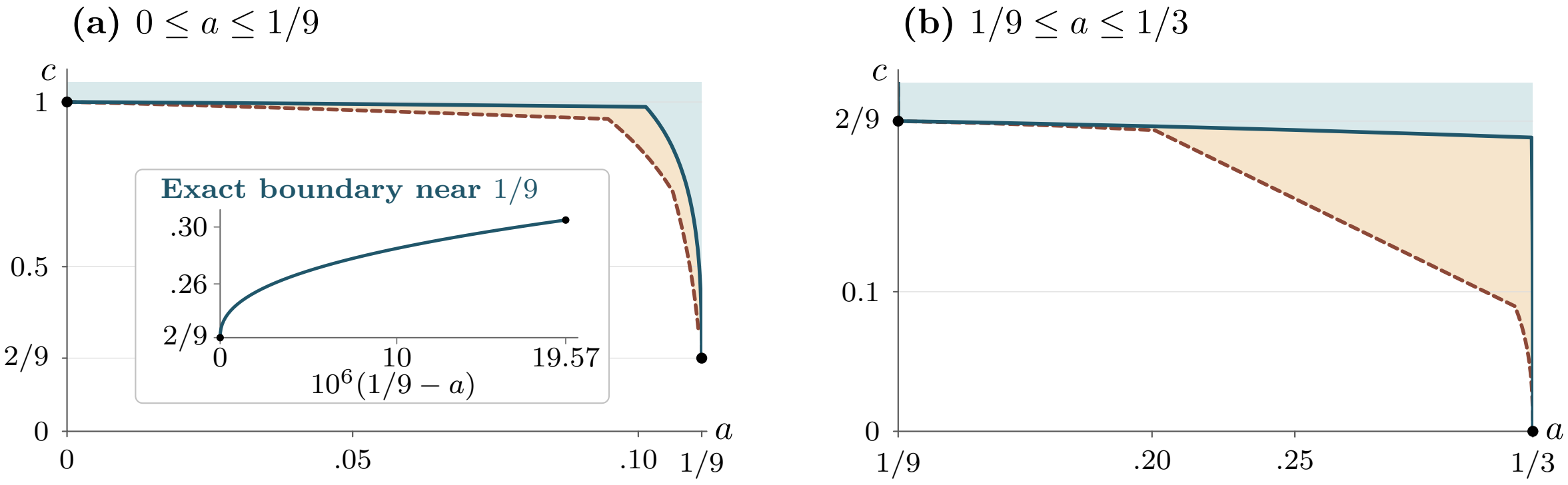

\begin{proposition}\label{prop:rightlower}
For \(1/9\le a\le1/3\), we have \(g_6(a)\ge L_R(a)\), where
\begin{equation}
 L_R(a)=
 \begin{cases}
 J(r_M/2),&1/9\le a\le a_M,\quad a=1/3+f_1(r_M)-J(r_M/2),\\
 5/12-a,&a_M\le a\le a_E,\\
 1/3-a+f_1(r_E),&a_E\le a\le1/3,\quad B_E(r_E)=a .
 \end{cases}
 \label{eq:rightlower}
\end{equation}
The parameters \(r_M,r_E\) are uniquely determined in \([0,r_*]\) on their respective intervals. In particular, \(g_6(1/4)\ge1/6\) and \(g_6(3/10)\ge7/60\).
\end{proposition}
\begin{proof}
For a minimizing law, \(g_6(a)=1/3-a+\eps\). If \(\eps\ge u\), then \(g_6(a)\ge5/12-a\), which dominates all three branches since \(f_1(r_M),f_1(r_E)\le u\) wherever defined.

Otherwise put \(R=f_1^{-1}(\eps)\), so \(r\le R<r_*\). In the middle case, \(J\) is decreasing, whence
\[
 a=\tfrac13+f_1(R)-C(\qq)\le\tfrac13+f_1(R)-J(R/2)<a_M .
\]
The upper bound increases continuously and strictly from \(1/9\) to \(a_M\) on \([0,r_*]\). Thus \(R\ge r_M\), giving \(g_6(a)\ge1/3-a+f_1(r_M)=J(r_M/2)\).

In the endpoint case, \(a\ge B_E(r)\ge B_E(R)>a_E\). Since \(B_E\) decreases strictly from \(1/3\) to \(a_E\), we have \(R\ge r_E\) and \(g_6(a)\ge1/3-a+f_1(r_E)\). Neither case permits \(a\in[a_M,a_E]\), where \(\eps\ge u\) is therefore necessary.
\end{proof}
For \(a\le1/9\), only the middle case is possible when \(\eps<u\), since \(B_E(r_*)>1/9\). Then \(a\ge B_M(r)>B_M(r_*)\). Inverting \(B_M\) on \([0,r_*]\) gives
\begin{equation}
 g_6(a)\ge\tfrac13-a+
 \begin{cases}
 u,&0\le a\le B_M(r_*),\\
 f_1\big(B_M^{-1}(a)\big),&B_M(r_*)\le a\le1/9 .
 \end{cases}
 \label{eq:leftcontact}
\end{equation}
Figure~\ref{fig:order6} shows the bounds on both intervals. The following values are rounded outwards.
\begin{center}
\begin{tabular}{@{}lcccc@{}}
\toprule
\(a\) & \(1/20\) & \(1/10\) & \(1/5\) & \(3/10\)\\
\midrule
Lower bound on \(g_6(a)\) & \(0.975213\) & \(0.863986\) & \(0.215758\) & \(7/60\)\\
Upper bound on \(g_6(a)\) & \(0.993870\) & \(0.985413\) & \(0.218570\) & \(0.212733\)\\
\bottomrule
\end{tabular}
\end{center}

\subsection{Exact local formulas for \texorpdfstring{\(g_6\)}{g6}}\label{sec:local}
Each construction in Propositions~\ref{prop:leftupper} and~\ref{prop:rightupper} traces a segment of an edge of \(\Pcal_6\). Indeed, the sixteen columns of the pair-incidence matrix in \eqref{eq:P} used by each family have rank fifteen (Appendix~\ref{app:edges}). We first show why edges suffice to determine the boundary near \(0\), \(1/9\) and \(1/3\).

\begin{lemma}\label{lem:edge}
Let \(\qq\) minimize \(C\) subject to \(A=a\) on \(\Pcal_6\), and let \(F\) be the smallest face of \(\Pcal_6\) containing \(\qq\). If a direction \(\mathbf v\) parallel to \(F\) satisfies \(D_{\mathbf v}A(\qq)>0\) and \(D_{\mathbf v}C(\qq)<0\), then \(F\) is an edge.
\end{lemma}
\begin{proof}
Both \(A\) and \(C\) are concave by concavity of entropy and conditional entropy in the joint law. They are smooth on the relative interior of \(F\), where the supports are fixed. Their sum \(H(\qq)-\log6\) is strictly concave.

If \(\dim F\ge2\), choose a nonzero direction \(\mathbf z\) parallel to \(F\) with \(D_{\mathbf z}A(\qq)=0\). Choose its sign so that \(D_{\mathbf z}C(\qq)\le0\). For small \(t>0\), concavity gives \(A(\qq+t\mathbf z)\le a\) and \(C(\qq+t\mathbf z)\le C(\qq)\), with at least one strict inequality. If \(A=a\), this contradicts minimality. Otherwise a small displacement along \(\mathbf v\) restores \(A=a\) and strictly lowers \(C\). Indeed, the directional derivatives along \(\mathbf v\) retain their signs in a relative neighborhood of \(\qq\), with \(D_{\mathbf v}A\) bounded away from zero. The required displacement tends to zero with \(t\).
\end{proof}

\begin{theorem}[Exact local boundary]\label{thm:local}
There exists \(0<\rho\le1/16\) such that
\begin{align}
 g_6(A_0(x))&=C_0(x) &&(0\le x\le\rho),\label{eq:locO}\\
 g_6(A_L(1-x))&=C_L(1-x) &&(0\le x\le1/64),\label{eq:locL}\\
 g_6(A_R(x))&=C_R(x) &&(0\le x\le\rho),\label{eq:locR}\\
 g_6(A_E(x))&=C_E(x) &&(0\le x\le\rho).\label{eq:locE}
\end{align}
For \(x>0\) in each of these ranges, every minimizing array law has exactly sixteen positive weights.
\end{theorem}
The proof establishes the existence of \(\rho\) without estimating its size. Formula~\eqref{eq:locL} determines \(g_6\) throughout \(h_2(63/128)/9\le a\le1/9\). At the left endpoint \(a=h_2(63/128)/9\simeq0.111091543\),
\[
 g_6(a)=1-a-\tfrac13\big[\varphi(127/64)+\varphi(63/64)+2\varphi(1/64)\big]
 \simeq0.3048897575.
\]

\begin{proof}
\emph{Reduction to a fixed edge.}
Consider \eqref{eq:locO}, \eqref{eq:locR} and \eqref{eq:locE}, with \(a_0=0,1/9,1/3\), respectively. If a formula or the support assertion fails arbitrarily close to \(a_0\), choose a sequence of minimizing laws witnessing the failure as \(a\to a_0\). Pass to a subsequence converging to \(\qq^0\). Continuity and the upper bound from the corresponding construction give \(C(\qq^0)=g_6(a_0)\), which we denote by \(c_0\).

At \(a_0=0\), the proof of Theorem~\ref{thm:F1} gives twelve equiprobable transversals covering each cell twice. At \(a_0=1/9\) or \(1/3\), Lemma~\ref{lem:major} and Theorem~\ref{thm:middle} give four \emph{light} labels of weight \(u=1/12\) and four \emph{heavy} labels of weight \(2u\). In all three cases \(\qq^0\) is a vertex. Indeed, at zero every convex decomposition stays on the same Latin square and hence has \(A=0\) in each component. In the other two cases \(\qq^0\) minimizes label entropy on all of \(\Pcal_6\). Strict concavity of label entropy excludes a nontrivial decomposition in each case.

Call the labels of \(\qq^0\) original and put \(r=\Pr(T\text{ is new})\) under a law \(\qq\) of the sequence. For all sufficiently large indices, every original weight is positive, so \(\qq^0\) belongs to the smallest face containing \(\qq\). Let \(\MM\) be the pair-incidence matrix in \eqref{eq:P}, with one column per array. Its original columns are independent by the vertex property. Thus the changes in the original weights are \(O(r)\). With \(\mathbf v=\qq-\qq^0\),
\[
 D_{\mathbf v}H(\qq)=-\sum_{T:q_T>0}v_T\log q_T
      =r\log(1/r)+O(r)>0,
\]
since the conditional entropy of the new label is bounded by \(\log|\mathcal T_6|\).

From the left, \(D_{\mathbf v}A(\qq)\le a-a_0<0\), so \(-\mathbf v\) satisfies Lemma~\ref{lem:edge}. From the right, the constructions give \(C(\qq)<c_0\), so \(D_{\mathbf v}C(\qq)\le C(\qq)-c_0<0\) and \(D_{\mathbf v}A(\qq)>0\). Thus \(\qq\) lies on an edge incident to \(\qq^0\). There are only finitely many edges, so we may pass to one fixed edge.

Write the original weights as \(q_i^0-rd_i\) and the new weights as \(rp_T\), where \(\mathbf d\) and the probability vector \(\mathbf p\) are constant along the edge. The losses \(d_i\) may have either sign, and
\begin{equation}
 \MM_{\rm old}\mathbf d=\MM_{\rm new}\mathbf p,\qquad
 \sum_i d_i=\sum_T p_T=1 .
 \label{eq:direction}
\end{equation}
Let \(S=\supp(\BB\qq^0)\) and let \(s\) be the probability of a row outside \(S\) when the label has law \(\mathbf p\). Separating vanishing and positive coordinates gives
\begin{equation}
 H(\qq)-H(\qq^0)=r\log(1/r)+O(r),\qquad
 A(\qq)-a_0=sr\log(1/r)+O(r).
 \label{eq:leading}
\end{equation}
From the right, \(C(\qq)<c_0\) forces \(s=1\), so all new rows lie outside \(S\). From the left, \(A(\qq)<a_0\) forces \(s=0\), so all new rows lie in \(S\).

\emph{To the right of zero.}
Every original triple has two equiprobable labels under \(\qq^0\). Along the edge their conditional entropy is \(1+O(r^2)\). Writing \(C_{\rm new}=H_{\mathbf p}(T\mid Y)\) for the conditional entropy under the new label law \(\mathbf p\), we obtain
\[
 C(\qq)=1-r+rC_{\rm new}+O(r^2).
\]
By \eqref{eq:leading}, \(r\sim a/\log(1/a)\). The construction for \(A_0(x)\) attains coefficient one in \(1-C\) on this scale, with \(r=x/3\). Hence \(C_{\rm new}=0\), so distinct new arrays share no triple.

Form a multigraph on the twelve original labels, with an edge \(e=ij\) for each Latin cell covered by \(i,j\). Each of the three projected pairs of that cell receives mass \(W_e=d_i+d_j\) from \(\mathbf p\) by \eqref{eq:direction}. A new array can cover at most one of them, since two would force the original triple. Thus \(0\le W_e\le1/3\), and each new array marks the eighteen distinct cells corresponding to its projected pairs, with \(W_e\ge p_T\). By Appendix~\ref{app:edges}, some perfect matching contains at least four of these marked cells. On that matching \(\sum_e W_e=\sum_i d_i=1\), so \(p_T\le1/4\) and \(H(\mathbf p)\ge2\).

Expanding the original entropy at \(u=1/12\) and adding the new contribution \(r\log(1/r)+rH(\mathbf p)\) gives
\[
 A(\qq)=r\log(1/r)+\big[\log(\mathrm e u)+H(\mathbf p)+1\big]r+O(r^2),
\]
where \(\mathrm e\) is the base of natural logarithms. If \(H(\mathbf p)>2\), the construction with four equally likely new labels reaches the same \(a\) at a larger mass \(r'\), with
\[
 r'-r\sim\frac{(H(\mathbf p)-2)r}{\log(1/r)}.
\]
Indeed, \(r'\sim r\) and the derivative of \(A_0(3r)\) with respect to \(r\) is \(\log(1/r)+O(1)\). This gain dominates the \(O(r^2)\) error in \(C\), contradicting minimality.

Thus \(\mathbf p\) is uniform on four labels. Each \(W_e\) is a multiple of \(1/4\) at most \(1/3\), and \(\sum_e W_e=6\) over all cells. Exactly 24 cells have \(W_e=1/4\), with one alternative symbol of conditional probability \(3r/2\), giving \(A=A_0(3r)\). Up to permutation, the only possibilities for \(4\mathbf d\) are
\[
 (1^{(4)},0^{(8)})\qquad\text{and}\qquad ((1/2)^{(10)},(-1/2)^{(2)})
\]
by Appendix~\ref{app:edges}. At fixed \(r\), the original entropy is
\[
 \sum_i\eta(u-rd_i)=12\eta(u)-r\eta'(u)-\frac{r^2}{2u\ln2}\sum_i d_i^2+O(r^3).
\]
The squared norms of \(4\mathbf d\) are 4 and 3, respectively. The first pattern therefore gives strictly smaller entropy for small \(r>0\). It yields \(C_0(3r)\) and sixteen labels, proving \eqref{eq:locO}.

\emph{To the right of \(1/9\).}
Number the light labels so that 1 and 2 share four triples and 3 and 4 share four more. Every other original triple determines its label. Put \(d_L=\sum_{i=1}^4d_i\). The conditional entropy at each shared triple is again \(1+O(r^2)\), so
\[
 2/9-C(\qq)=r\big(2d_L/3-C_{\rm new}\big)+O(r^2).
\]
A new array outside \(S\) covers at most nine of the 36 projected pairs covered by light labels (Appendix~\ref{app:local}). Summing \eqref{eq:direction} over these pairs gives \(18d_L\le9\). In \eqref{eq:rightone}, \(r=2t/3\) and \(2/9-C_R(t)=r/3+O(r^2)\). Since \(r\sim(a-1/9)/\log(1/(a-1/9))\), minimality forces \(C_{\rm new}=0\), \(d_L=1/2\) and exactly nine light pairs in each new array used.

The incidence calculation in Appendix~\ref{app:edges} gives
\[
 d_5=\cdots=d_8=1/8,\qquad d_1+d_2=d_3+d_4=1/4,\qquad d_i\ge0 .
\]
Each new array covers a heavy pair, so \(p_T\le1/8\) and \(H(\mathbf p)\ge3\). At fixed \(r\), concavity implies that the original entropy is least when the losses in each light pair are \((1/4,0)\) in either order. These are the original weights of the second family in Table~\ref{tab:families} at \(t=3r/2\). Let \(\Delta\) be the excess original entropy over this minimum. The weight of each light pair is fixed and four of its six rows are shared. Hence
\[
 C-C_R(t)=\tfrac23\Delta,\qquad
 A-A_R(t)=\tfrac13\Delta+r\big(H(\mathbf p)-3\big)\ge0 .
\]
As \(A_R\) increases and \(C_R\) decreases, the curve at the given \(a\) gives a value at most \(C\). Equality requires \(H(\mathbf p)=3\), hence eight equiprobable new labels. This proves \eqref{eq:locR}.

\emph{To the left of \(1/3\).}
Here \(s=0\). The 24 heavy triples have fixed probability \(1/36\). The remaining triples form three disjoint binary cubes, each a product of three two-element sets. Every light array uses two opposite vertices of each cube (Appendix~\ref{app:finite}). Adjacent probabilities on a cube sum to \(1/36\), so the eight probabilities on cube \(j\) are \((1\pm rt_j)/72\), four of each. Appendix~\ref{app:local} gives \(|t_j|\le3/2\) and \(\sum_j|t_j|\le3\). Thus
\[
 \delta=\tfrac13-A=\frac19\sum_{j=1}^3\left[1-h_2\left(\frac{1+rt_j}{2}\right)\right]
      =\frac{r^2}{18\ln2}\sum_{j=1}^3t_j^2+O(r^4).
\]
The maximum sum of squares is \(9/2\), attained in \eqref{eq:righttwo} with \(\theta=3r/2\). Any smaller positive sum requires a strictly larger leading coefficient of \(\sqrt\delta\) in \(r\), hence greater label entropy at the same \(a\) by \eqref{eq:leading}. A zero sum gives \(\delta=0\). We may therefore assume \((|t_1|,|t_2|,|t_3|)=(3/2,3/2,0)\).

On each changing cube, call the increasing vertices positive and the decreasing ones negative. The difference between the two parity masses increases by \(8(3r/2)/72=r/6\). An array uses at most two vertices of a cube, and if it uses two they are opposite. Original labels contribute zero imbalance and new labels contribute at most \(1/6\) per unit mass. Equality requires each new array to use just one positive vertex and no negative vertex on each changing cube.

Each negative vertex loses triple probability \(r/48\) from a single light array. Thus \(d_1=\cdots=d_4=1/8\) and \(\sum_{i=5}^8d_i=1/2\). Each vertex of the unchanged cube must receive new label mass \(1/8\) under \(\mathbf p\). Every eligible new array uses exactly one such vertex (Appendix~\ref{app:edges}), so \(p_T\le1/8\). At fixed \(r\) the first-order changes in original entropy agree because both weight classes have fixed total losses. An edge with \(H(\mathbf p)>3\) would therefore exceed the label entropy in \eqref{eq:righttwo} by \(r(H(\mathbf p)-3)+O(r^2)\). Equality requires one array of mass \(1/8\) per unchanged vertex. Appendix~\ref{app:edges} then gives \(d_5=\cdots=d_8=1/8\). The sixteen weights are precisely those in the third family of Table~\ref{tab:families} at \(\theta=3r/2\), proving \eqref{eq:locE}.

These three cases exclude a sequence of failures on any fixed edge. Finiteness gives a common \(\rho>0\).

\emph{To the left of \(1/9\).}
Here we give an explicit range. For \(a=A_L(t)<1/9\), we claim
\begin{equation}
 g_6(a)\ge\min\{5/12-a,C_L(t)\}.
 \label{eq:strongleft}
\end{equation}
If a minimizing law has \(H(\qq)-H(\uu)\ge1/12\), the first term suffices. Otherwise Appendix~\ref{app:local} rounds it to a middle configuration \(\qq^0\) with new mass \(0<r<1/48\). An endpoint configuration would imply \(A\ge B_E(r)>1/9\). By Appendix~\ref{app:separation}, the law lies on an edge at \(\qq^0\), all rows remain in its triple support, and comparison of the feasible edge directions gives \(C(\qq)\ge C_L(t)\), with equality only for laws on sixteen labels. This proves \eqref{eq:strongleft}.

For \(t=1-x\) the label weights of this family are
\begin{equation}
 \mathbf P(x)=\tfrac1{12}\big((2-x)^{(4)},(1-x)^{(4)},x^{(8)}\big).
 \label{eq:sharedweights}
\end{equation}
On \([0,1/64]\), \(H(\mathbf P(x))\) increases, since its derivative for \(x>0\) is \(\frac13\log((2-x)(1-x)/x^2)\). The rational logarithm bounds in Appendix~\ref{app:finite} give \(H(\mathbf P(1/64))-H(\uu)<1/12\). Hence \(C_L(1-x)<5/12-a\) on this interval, and \eqref{eq:strongleft} and \eqref{eq:leftupper} prove \eqref{eq:locL} and the support claim.
\end{proof}

The four formulas give different rates of change on the two sides of \(1/9\).
\begin{corollary}\label{thm:asymcontacts}
As \(\delta\downarrow0\),
\begin{align}
 1-g_6(\delta)&\sim\frac{\delta}{\log(1/\delta)},\label{eq:origin}\\
 g_6(1/9-\delta)-2/9&\sim\sqrt{2\ln2}\,\sqrt\delta\log(1/\delta),\label{eq:contactL}\\
 2/9-g_6(1/9+\delta)&\sim\frac{\delta}{3\log(1/\delta)},\label{eq:contactR}\\
 g_6(1/3-\delta)&\sim\sqrt{\ln2}\,\sqrt\delta\log(1/\delta).\label{eq:contactE}
\end{align}
Thus \(g_6\) is continuous at \(0,1/9,1/3\). Its right derivative vanishes at \(0\) and \(1/9\), and its left difference quotient tends to \(-\infty\) at \(1/9\) and \(1/3\).
\end{corollary}
\begin{proof}
On the two right-hand curves in Theorem~\ref{thm:local}, the new mass \(r\) equals \(x/3\) and \(2x/3\), respectively. In both cases \(\delta=r\log(1/r)+O(r)\). The decreases in \(C\) are \(r+O(r^2)\) and \(r/3+O(r^2)\), giving \eqref{eq:origin} and \eqref{eq:contactR}.

On the left of \(1/9\) and \(1/3\), the weights are \(\mathbf P(x)\) in both cases, so \(C-c_0=\frac23x\log(1/x)+O(x)\) for the respective limiting heights \(c_0=2/9,0\). Expanding \(h_2((1+x)/2)\) gives \(\delta=x^2/(18\ln2)+O(x^4)\) and \(\delta=x^2/(9\ln2)+O(x^4)\), respectively. Substitution proves \eqref{eq:contactL} and \eqref{eq:contactE}.
\end{proof}

\subsection{A support bound and a convergent search}
Outside the intervals in Theorem~\ref{thm:local}, a general support bound is useful. At order six, every minimizer in \eqref{eq:gv} uses at most 201 of the \(518\,400\) arrays. Fix a feasible triple law \(\ww\). On its \emph{fiber} \(\mathcal F(\ww)=\{\qq\ge0:\BB\qq=6\ww\}\), the pair-cover equations hold automatically and minimizing \(C(\qq)\) amounts to minimizing \(H(\qq)\). The columns of \(\BB\) indexed by positive weights must therefore be independent at a minimizer. Otherwise one could perturb the weights in both directions within the fiber, contradicting strict concavity.

For each coordinate and symbol, the rows of \(\BB\) with that symbol in that coordinate sum to the all-ones vector. Subtracting the sum for symbol \(5\) from the other five gives 15 independent relations over the three coordinates. Indeed, a dependence would give \(\alpha_1(x_1)+\alpha_2(x_2)+\alpha_3(x_3)=0\) for every triple, with each \(\alpha_i\) summing to zero on \(I_6\). Varying one coordinate at a time forces each \(\alpha_i\) to be constant and hence zero. Thus \(\operatorname{rank}\BB\le216-15=201\).

A fiber need not be a face of \(\Pcal_6\). The fiber of the uniform triple law contains the uniform array law, which lies in the relative interior of \(\Pcal_6\). The fiber is proper since the laws in Table~\ref{tab:twoarrays} give nonuniform triples. Fixing \(a\) prescribes only \(H(\ww)=2\log6+a\), leaving the triple law free to vary subject to feasibility.

Fix \(0\le a<\log6\). For \(m=1,2,\ldots\), enumerate the laws \(\mathbf p\in\Pcal_6\) with \(m\mathbf p\) integral, independent columns of \(\BB\) on their support, and \(A(\mathbf p)\le a\). Interpolate each law with the full-cube law \eqref{eq:fullcube} until \(A=a\). The parameter is unique because triple entropy increases strictly toward the uniform law. Interpolation may add labels.

The running minimum of the resulting heights converges to \(g_6(a)\). To see this, restrict \(\Pcal_6\) to the support of a minimizer \(\qq\). If \(\qq\) is a vertex of this rational polytope, the search reaches it. Otherwise \(\qq\) lies inside a nontrivial segment of the polytope. Independence of the active columns makes \(H(\BB\qq/6)\) strictly concave along the segment. Hence there are arbitrarily close laws with smaller \(A\), which we may take rational by density. Their interpolation parameters tend to zero, since any positive step from \(\qq\) toward the full-cube law increases \(A\). Continuity of \(C\) proves convergence. This argument proves convergence in exact arithmetic but gives no stopping rule for a prescribed error. The full-cube law itself attains \(g_6(\log6)=0\).

\section{Discussion}\label{sec:discussion}
At order six the two facets describe opposite cases. A row leaves two equiprobable transversals under an optimal law on \(F_1\) and identifies its array on \(F_2\). Theorem~\ref{thm:local} describes four intervals between these cases. How far does each formula extend? In particular, do the minima in \eqref{eq:leftupper} and \eqref{eq:rightupper} give \(g_6\) throughout their respective intervals, or can a different pattern of shared rows lower the conditional entropy?

Taking the closure of the entropy region before intersecting with \(G\) changes the answer. Each generator has a positive multiple in \(\Gamma_4^*\), so the closed convex cone \(\overline{\Gamma_4^*}\) contains \(G\) \cite{yeung}. Yet \(G^*\) is closed. In a convergent sequence in \(G^*\), the values \(a+b=\log v\) eventually stabilize. At fixed \(v\), compactness of \(\Pcal_v\) and continuity of \(A,C\) preserve \eqref{eq:model} in the limit. Since \(G\) also contains polymatroids with \(a+b\) strictly between successive values of \(\log v\),
\[
 \overline{G\cap\Gamma_4^*}=G^*
 \ \subsetneq\ G\cap\overline{\Gamma_4^*}=G.
\]

For other families of faces of \(\Gamma_n\), the elemental inequalities tight on every member define the smallest face containing the family. When do these equalities force uniform marginals and a common structure for the conditional arrays? For \(G\), each pair \((X_i,X_4)\), \(i\le3\), determines the entire vector. In higher dimensions, conditioning on different subsets may give several arrays whose projections must agree. A further question is how many entropy parameters can vary continuously once the marginal support sizes are fixed.
\appendix
\renewcommand{\thesection}{\Alph{section}}
\titleformat{\section}{\centering\normalfont\large\scshape}{Appendix \thesection.}{.45em}{}
\section{Order-six incidence calculations}\label{app:finite}
Run \texttt{python3 verify.py} in the verification directory to check the arrays and rational certificates. The programs use only the standard library of Python 3.10 or later.

\subsection{Transversal covers and packings}
A Latin square is \emph{reduced} if its first row and column are in natural order. Appending permutation rows with prescribed first entries and rejecting repeated symbols in any column gives \(9\,408\) reduced squares of order six in twelve main classes \cite{mckay}. We number the classes in McKay's order, starting at one.

For each representative \(L\), test all 720 permutations \(p\) of \(I_6\). Those with six distinct values \(L(i,p(i))\) give the columns of \(\MM_L\). The ranks are as follows.
\begin{center}\small
\begin{tabular}{@{}lrrr@{}}
\toprule Main classes (McKay order)&Transversals&\(\operatorname{rank}\MM_L\)&
\(\operatorname{rank}[\MM_L\mid\one]\)\\\midrule
1--5, 12&0&0&1\\
6&24&17&17\\
7&32&20&21\\
8, 11&8&7&8\\
9, 10&8&8&9\\\bottomrule
\end{tabular}
\end{center}
Only class 6 gives a consistent system. Its representative has rows
\[
 \texttt{012345},\quad\texttt{134052},\quad\texttt{201534},\quad
 \texttt{325401},\quad\texttt{450123},\quad\texttt{543210}.
\]
This class contains 108 reduced squares. Row reduction of \(\MM_L\mathbf x=\one\) gives \(\mathbf x=\mathbf d+\mathbf D\mathbf y\) with seven free coordinates. At a vertex, seven independent nonnegativity constraints are tight. For each of the \(\binom{24}{7}=346\,104\) choices of \(J\), solve \(\mathbf D_J\mathbf y=-\mathbf d_J\) when \(\mathbf D_J\) is nonsingular. Rejecting infeasible solutions and duplicates leaves the 110 vertices of Table~\ref{tab:vertices}. Successive half-space intersections in rational arithmetic give the same list.

For a \emph{packing} \(\mathbf x\ge0\), \(\MM_L\mathbf x\le\one\), put \(S=\sum_T x_T\) and \(E=\sum_T\eta(x_T)\). Every class except class 6 has a certificate \(\mathbf y\ge0\) with \(\MM_L^{\mathsf T}\mathbf y\ge\one\) and \(\sum_i y_i\le4\), giving \(S\le\mathbf y^{\mathsf T}\MM_L\mathbf x\le4\). For class 6 we use
\begin{equation}
 E\ge
 \begin{cases}
 7S-28,&4\le S\le9/2,\\
 3S-10,&9/2\le S\le5,\\
 S,&5\le S\le6 .
 \end{cases}
 \label{eq:packingcertificate}
\end{equation}
The transversals with \(x_T>1/2\) must be disjoint. Under 240 symmetries of the square, the 335 disjoint families, including the empty family, reduce to seven representatives. For each, the certificate restricts the selected weights to \([1/2,1]\) and all others to \([0,1/2]\), then successively bisects these intervals.

On each final interval, concavity bounds \(\eta(x_T)\) below by its chord. Summing gives an affine lower bound on \(E\). Nonnegative rational multipliers for the cell, mass, and interval constraints certify \eqref{eq:packingcertificate} from this bound. The three ranges require \(2\,034\), \(4\,432\), and \(3\,113\) leaves, respectively.

The program checks every symmetry, subdivision, and dual certificate. For logarithms of positive endpoints it reduces the argument to \([1,2]\) and uses
\[
 \ln x=2\sum_{j\ge0}\frac{z^{2j+1}}{2j+1},
 \qquad z=\frac{x-1}{x+1},
\]
with a geometric bound on the tail. Substituting \(S=6(1-r)\) in \eqref{eq:packingcertificate} gives \(E/6\ge\psi(r)\), as used in Proposition~\ref{prop:leftlower}.

\subsection{Enumeration of the equality laws}
An equality law has four \emph{light} arrays of weight \(1/12\) and four \emph{heavy} arrays of weight \(1/6\). Relabel one light array to have rows \((i,i,i)\).

In columns \(1,2\), every pair used by a light array occurs twice. At each \(i\) the four arrays thus give \((i,i)\) twice and \((i,p(i))\) twice. Since the second columns are permutations, \(p\) is a derangement. Give \(i\) the \emph{color} of the other array using \((i,i)\). This color is constant on each cycle of \(p\). Indeed, the array using the identity at \(i\) must also do so at \(p^{-1}(i)\) to avoid repeating \(i\). Columns \(1,3\) similarly give a derangement \(q\) and a second coloring.

By simultaneous relabeling, take one \(p\) of each cycle type \(2+2+2\), \(2+4\), \(3+3\), or \(6\). Name the three colors in order of first occurrence in the first coloring. For the second, test every derangement and every coloring of its cycles. Reject duplicate arrays and require twelve distinct pairs in columns \(2,3\), each occurring twice.

Let \(k\) count the positions where the two colors differ. At each such position the four light arrays realize all four combinations of the two second and two third symbols, giving two binary cells. Where the colors agree, two distinct triples occur twice each. Heavy arrays contribute only deterministic cells. Hence \(A=2k/36\). The counts are
\begin{center}\small
\begin{tabular}{@{}lrrrr@{}}
\toprule Choices examined&Retained&\(k=0\)&\(k=2\)&\(k=6\)\\\midrule
\(19\,350\)&97&1&56&40\\\bottomrule
\end{tabular}
\end{center}
To add the heavy arrays, choose an uncovered pair and try each array containing it that uses only uncovered pairs. Remove its 18 pairs and repeat until each pair is covered exactly once or no choice remains.

For \(k=0\) no completion exists. For \(k=2\), the 56 coloring choices give 42 unordered sets of light arrays, each with 16 heavy completions, hence \(42\cdot16=672\) middle configurations.

For \(k=6\), the 40 choices give 36 light sets containing the identity array. Their triples form the same three cubes \(\{2j,2j+1\}^3\), \(j=0,1,2\), with 256 heavy completions. Now fix only the cubes and drop the identity requirement. Each light array uses two opposite vertices in each cube, since its two rows there differ in all three coordinates. Index the arrays by their opposite pairs in the first cube. Assigning the pairs in each remaining cube independently gives \((4!)^2=576\) decompositions, of which \((3!)^2=36\) contain the identity. The \(576\cdot256=147\,456\) endpoint configurations form 43 orbits under coordinate permutations, simultaneous permutations of the three blocks, and independent swaps within each block in each coordinate.

The eight pair-incidence columns are independent. In a null vector, the heavy entries vanish by their unique pairs. Every two light labels share a pair, so \(d_i+d_j=0\) for \(i\ne j\), forcing all four entries to vanish. Each light label occurs in four shared triples and two binary cells in the middle case, and in six binary cells with no shared triples in the endpoint case. In the middle case the eight triples of probability \(1/72\) form a binary cube, with each light array using two opposite vertices.

\section{Array constructions for the bounds}\label{app:arrays}
The twelve permutations \(p\) in Table~\ref{tab:originarrays} give the transversals \((i,p(i),L(i,p(i)))_{i\in I_6}\). They cover each cell twice, so their uniform law gives \((A,C)=(0,1)\).

For the second law, choose \((d,k)\) uniformly from the last column and use rows \((i,i+d,i+k)\) modulo six. Each of \(d,k,k-d\) takes each value twice, and the triple determines both differences. Thus \((A,C)=(1,0)\). Since \(L(i,i+d)\ne i+k\) for all 72 rows, the supports are disjoint.
\begin{table}[!ht]
\centering\small
\caption{Two laws with disjoint triple supports for Proposition~\ref{prop:leftupper}.}\label{tab:originarrays}
\begin{tabular}{@{}ccccc@{}}
\toprule \(i\)&Row \(i\) of \(L\)&\multicolumn{2}{c}{Transversal permutations \(p\)}&\(k\) for \(d=i\)\\
\midrule
0&\texttt{103524}&\texttt{014352}&\texttt{045231}&3,5\\
1&\texttt{354201}&\texttt{102435}&\texttt{152340}&1,2\\
2&\texttt{512043}&\texttt{231540}&\texttt{240153}&0,4\\
3&\texttt{245310}&\texttt{325401}&\texttt{354012}&0,2\\
4&\texttt{031452}&\texttt{403125}&\texttt{420513}&4,5\\
5&\texttt{420135}&\texttt{513024}&\texttt{531204}&1,3\\
\bottomrule
\end{tabular}
\end{table}

In Table~\ref{tab:families}, the numerators \(12q_{\TT}\) for arrays covering each projected pair sum to two for all parameters, as required by \eqref{eq:P}. For each triple, dividing the sum of the corresponding numerators by 72 gives its probability.
\begin{table}[!ht]
\centering\small\setlength{\tabcolsep}{4pt}
\caption{Three families of array laws with affine weights and permutations in one-line notation.}\label{tab:families}
\begin{tabular}{@{}ccc@{\quad}ccc@{\quad}ccc@{}}
\toprule
\multicolumn{3}{c}{Left curve \eqref{eq:leftupper}}&
\multicolumn{3}{c}{Right curve \eqref{eq:rightone}}&
\multicolumn{3}{c}{Endpoint curve \eqref{eq:righttwo}}\\
\cmidrule(r){1-3}\cmidrule(lr){4-6}\cmidrule(l){7-9}
\(\pi\)&\(\sigma\)&\(12q\)&\(\pi\)&\(\sigma\)&\(12q\)&\(\pi\)&\(\sigma\)&\(12q\)\\\midrule
\texttt{254013}&\texttt{320451}&$1+t$&\texttt{012345}&\texttt{012345}&$1-2t$&\texttt{250431}&\texttt{104235}&$2-\theta$\\
\texttt{340521}&\texttt{235014}&$1+t$&\texttt{012345}&\texttt{012354}&$1$&\texttt{345012}&\texttt{452103}&$2-\theta$\\
\texttt{425130}&\texttt{541203}&$1+t$&\texttt{103254}&\texttt{230145}&$1-2t$&\texttt{421503}&\texttt{041352}&$2-\theta$\\
\texttt{531402}&\texttt{453120}&$1+t$&\texttt{103254}&\texttt{230154}&$1$&\texttt{534120}&\texttt{513420}&$2-\theta$\\
\texttt{025314}&\texttt{041352}&$1-t$&\texttt{245013}&\texttt{401532}&$2-t$&\texttt{012354}&\texttt{230541}&$1-\theta$\\
\texttt{051243}&\texttt{023541}&$1-t$&\texttt{354120}&\texttt{523401}&$2-t$&\texttt{012354}&\texttt{325014}&$1-\theta$\\
\texttt{132540}&\texttt{152043}&$1-t$&\texttt{431502}&\texttt{145023}&$2-t$&\texttt{103245}&\texttt{230541}&$1-\theta$\\
\texttt{142035}&\texttt{132405}&$1-t$&\texttt{520431}&\texttt{354210}&$2-t$&\texttt{103245}&\texttt{325014}&$1-\theta$\\
\texttt{213405}&\texttt{304125}&$1-t$&\texttt{043152}&\texttt{243105}&$t$&\texttt{023514}&\texttt{245301}&$\theta$\\
\texttt{304251}&\texttt{210534}&$1-t$&\texttt{052314}&\texttt{350142}&$t$&\texttt{052134}&\texttt{205431}&$\theta$\\
\texttt{403152}&\texttt{514230}&$1-t$&\texttt{124053}&\texttt{014325}&$t$&\texttt{132405}&\texttt{310254}&$\theta$\\
\texttt{510324}&\texttt{405312}&$1-t$&\texttt{135204}&\texttt{135240}&$t$&\texttt{143025}&\texttt{350124}&$\theta$\\
\texttt{012345}&\texttt{012345}&$t$&\texttt{210435}&\texttt{230541}&$t$&\texttt{205341}&\texttt{132045}&$\theta$\\
\texttt{013254}&\texttt{104532}&$t$&\texttt{312540}&\texttt{021435}&$t$&\texttt{314250}&\texttt{423510}&$\theta$\\
\texttt{102345}&\texttt{012345}&$t$&\texttt{401325}&\texttt{512043}&$t$&\texttt{410352}&\texttt{024513}&$\theta$\\
\texttt{103254}&\texttt{104532}&$t$&\texttt{503241}&\texttt{402315}&$t$&\texttt{501243}&\texttt{531042}&$\theta$\\
\bottomrule
\end{tabular}
\end{table}

\section{Local estimates at \texorpdfstring{\(a=1/9\) and \(a=1/3\)}{a=1/9 and a=1/3}}\label{app:local}
\subsection{Rounding the eight largest weights}
Let \(q_1\ge q_2\ge\cdots\) be the weights of \(\qq\in\Pcal_6\). Put \(u=1/12\) and \(r=\sum_{i>8}q_i\), and suppose \(\eps=H(\qq)-H(\uu)<u\). If \(r\ge u/2\), splitting the last positive weight of \(\uu\) into two equal parts still gives a vector majorizing \(\qq\). Only the eighth partial sum decreases, to \(1-u/2\ge1-r\). The split increases entropy by \(u\), contradicting \(\eps<u\). Hence \(r<u/2\). By the same partial sums, \(((2u)^{(4)},u^{(3)},u-r)\) majorizes the first eight weights of \(\qq\).

Call one of the first eight labels \emph{private} if it covers a pair covered by none of the other seven. Since \(r<1/6\), these eight labels cover all 108 pairs. Let \(n_j\) count pairs covered by exactly \(j\) of them. Each label covers 18 pairs, so
\[
 \sum_j n_j=108,\qquad \sum_j jn_j=144,\qquad
 \sum_{j\ge2}jn_j\le2\sum_{j\ge2}(j-1)n_j=72.
\]
Each nonprivate label accounts for 18 incidences with repeated pairs, so at least four labels are private.

A private label has weight at least \(2u-r>1/8\). If five were private, their pair projections would be disjoint. Every other array would share a pair with one of them, since six disjoint projections are impossible. The next three weights would then be at most \(r\) each, giving total mass at most \(5/6+4r<1\).

Thus exactly four labels are private. Equality in the incidence bound forces them to cover 72 pairs once and the others to cover 36 pairs twice. Assigning weights \(2u\) and \(u\), respectively, gives an equality law \(\qq^0\). Call its eight labels \emph{original} and all others \emph{new}.

Group the 108 pairs by the set of original labels covering them. Each pair in a group requires the same mass from new labels. A new label of weight greater than \(r/2\) must cover all or none of each group, since the other new labels together have mass less than \(r/2\).

Covering a whole private group forces an array to be the corresponding private array. Avoiding all private groups leaves eight candidates per middle configuration and 64 per endpoint representative. Testing the six groups indexed by pairs of light labels leaves only the four original light arrays. This check covers all 672 middle configurations and all 43 endpoint representatives. Thus each new weight is at most \(r/2\).

For \(r>0\), the conditional entropy among new labels is therefore at least one bit. Their contribution to \(H(\qq)\) is at least \(\eta(r)+r\). Combining this with the majorization of the first eight weights gives
\begin{equation}
 \eps\ge\eta(u-r)+\eta(r)-\eta(u)+r=u h_2(r/u)+r=f_1(r).
 \label{eq:outside}
\end{equation}
The inequality also holds for \(r=0\). Since \(f_1\) increases on \([0,u/2]\) and \(f_1(u/4)>u\), we obtain \(r\le f_1^{-1}(\eps)<r_*<u/4\).

\subsection{Bounds for a rounded configuration}
Write \(\ell_1,\ldots,\ell_4\) for the weights under \(\qq\) of the light labels of \(\qq^0\), and put \(d=4u-\sum_i\ell_i\). Every two light labels share a projected pair, so \(\ell_i+\ell_j\le2u\) for \(i\ne j\). Summing gives \(d\ge0\), and the four heavy weights are at most \(2u\) each, so \(d\le r\). At fixed \(d\), the light weights lie in the convex hull of the permutations of
\begin{equation}
 (u-d,u,u,u),\qquad(u+d/2,u-d/2,u-d/2,u-d/2).
 \label{eq:lightvertices}
\end{equation}
Indeed, the deficits \(u-\ell_i\) have nonnegative pair sums. If one equals \(-z<0\), the other three are at least \(z\). Subtracting the corresponding permutation of \(z(-1,1,1,1)\) leaves a nonnegative vector. Thus the deficits are nonnegative combinations of unit vectors and permutations of \((-1,1,1,1)\). Fixing their sum at \(d\) gives \eqref{eq:lightvertices}.

\emph{A lower bound on \(A\).}
In a binary cell of \(\qq^0\), the original symbols have conditional probabilities at least \(6\ell_i\) and \(6\ell_j\) under \(\qq\). Put \(m=6\min\{\ell_i,\ell_j\}\le1/2\). No symbol has probability above \(1-m\), so the cell entropy is at least \(h_2(m)\). This bound is concave in the light weights since \(m\) is concave and \(h_2\) is increasing and concave on \([0,1/2]\). It suffices to average it at the two types in \eqref{eq:lightvertices}.

In the first type, the exceptional label occurs in half the binary cells, two of four in a middle configuration or six of twelve in an endpoint configuration. The bound is \(h_2(1/2-6d)\) there and one bit in the rest. In the second type, each binary cell gives \(h_2(1/2-3d)\ge(1+h_2(1/2-6d))/2\) by concavity. Averaging over all 36 cells and using \(d\le r\) gives \(A\ge B_M(r)\) in the middle case and \(A\ge B_E(r)\) in the endpoint case.

\emph{A lower bound on \(C\) in a middle configuration.}
Let \(N=\one_{\{T\text{ is new}\}}\). By the chain rule, \(C=H(N\mid Y)+H(T\mid N,Y)\). The contribution \(\Pr(N=0)H(T\mid Y,N=0)\) is a sum of \(F(\ell_i,\ell_j)/6\) over eight shared triples. This sum is concave in the light weights. Each light label occurs in four shared triples, so evaluation at \eqref{eq:lightvertices} gives the two expressions whose minimum is \(J(d)\).

Put \(b'=\Pr(N=1,\,Y\in\supp(\BB\qq^0))\). Let \(\mathcal L\) be the 36 projected pairs covered by light labels. An array with no original triple covers at most nine such pairs. The program verifies this by testing all \(720^2\) arrays for each of five representatives of the 672 middle configurations, with class sizes \(288,64,64,128,128\).

Summing \eqref{eq:P} over \(\mathcal L\) gives a total contribution of \(18d\) from new labels. Those containing an original triple have mass at most \(6b'\), since each produces such a triple with probability at least \(1/6\). Counting at most 18 incidences for these labels and nine for the rest gives
\[
 18d\le9r+54b',\qquad d\le r/2+3b'.
\]

For an original triple, let \(x,y\) be its masses from original and new labels. Then \(x\ge(u-r)/6\), \(y\le r/6\), and its contribution to \(H(N\mid Y)\) is \(F(x,y)\). For \(r>0\), monotonicity in \(x\) and concavity in \(y\) give
\[
 F(x,y)\ge \frac{6y}{r}F\bigl((u-r)/6,r/6\bigr)
          =\frac{y}{r}u h_2(r/u).
\]
Summing gives \(H(N\mid Y)\ge u h_2(r/u)b'/r\).

On \([0,u/4]\), both functions defining \(J\) are decreasing and \(1\)-Lipschitz. Their absolute derivatives are at most \(\frac23\log(7/3)\) and \(\frac23+\frac13\log(9/7)\), respectively. Thus \(J(d)\ge J(r/2)-3b'\). Since \(u h_2(r/u)/r\ge4h_2(1/4)>3\), we obtain
\[
 C\ge J(d)+u h_2(r/u)b'/r\ge J(r/2).
\]
For \(r=0\), the weights coincide with those of \(\qq^0\), giving equality.

\subsection{Changes on a fixed triple support}
Let \(S\) be the triple support of an equality law \(\qq^0\). A projected pair occurring in only one triple of \(S\) fixes that triple's probability at \(1/36\) as long as the support stays in \(S\). The triples of probability \(1/72\) form one binary cube at \(a_0=1/9\) and three disjoint binary cubes at \(a_0=1/3\). This follows by joining triples sharing a projected pair in the configurations of Appendix~\ref{app:finite}.

Write \(\qq=\qq^0+r\mathbf v\), where \(\mathbf v\) equals \(-\mathbf d\) on original labels and \(\mathbf p\) on new labels in \eqref{eq:direction}. Along each edge of a cube the changes have opposite signs and equal magnitudes. For a reference triple \(\mathbf x_j\) of cube \(j\), put
\[
 t_j=12\sum_{T:\,\mathbf x_j\ {\rm is\ a\ row\ of}\ \TT}v_T .
\]
The probabilities on cube \(j\) are \((1\pm rt_j)/72\), four of each. We use \(|t_j|\le3/2\) and, for three cubes, \(\sum_j|t_j|\le3\). To certify \(\sum_j n_jt_j\le k\), the program verifies rational multipliers \(\mathbf y\) and \(\nu\le k\) satisfying
\[
 \mathbf y^{\mathsf T}\MM_T+\nu\,\one_{\{T\ {\rm new}\}}
 \ge 12\sum_{j:\,\mathbf x_j\ {\rm is\ a\ row\ of}\ \TT} n_j
\]
for every array supported in \(S\), with equality on original labels. Multiply by \(v_T\) and sum. Since \(\MM\mathbf v=0\) and only original entries can be negative, \(\sum_jn_jt_j\le\nu\). Signed unit vectors certify the individual bounds and the eight sign vectors certify the sum bound. This requires \(672\cdot2=1\,344\) certificates for one cube and \(43(6+8)=602\) for three.

\section{Incidence calculations for the local formulas}\label{app:edges}
Exact elimination on the \(108\times16\) pair-incidence matrices from Tables~\ref{tab:originarrays} and~\ref{tab:families} and the exchanges in Proposition~\ref{prop:leftupper} gives rank 15 for all four families. Representative indices start at zero.

\subsection{To the right of zero}
Under the 240 symmetries of the feasible Latin square, the 22 optimal double covers form two orbits of sizes 20 and 2. Their multigraphs have 544 and 368 perfect matchings, respectively, counted by matching the first remaining vertex recursively. For each of the \(720^2\) arrays, discard those with a triple on the Latin square. Each of the remaining \(168\,840\) arrays marks eighteen distinct cells through its projected pairs. In both graphs some perfect matching contains at least four marked cells for every such array.

Choose twelve independent rows of the \(36\times12\) cell-by-label matrix \(\mathbf N\) of each cover. Solve for \(4\mathbf d\) on these rows with all \(2^{12}\) binary right sides, retaining solutions with \(\mathbf N(4\mathbf d)\) binary and \(\sum_i4d_i=4\). The two patterns in the proof of \eqref{eq:locO} occur 6 and 39 times for the first cover and 0 and 30 times for the second.

\subsection{To the right of \texorpdfstring{\(1/9\)}{1/9}}
Number the light labels so that pairs \(12\) and \(34\) each share four triples. Among arrays avoiding \(S\), those covering nine light pairs number 832 for representative 0 and 896 for each of \(16,17,224,225\). In all five cases \eqref{eq:direction} has rank 54. The augmented rank is 55 except for representative 0, where it remains 54 even after adding \(8d_i=1\) for \(5\le i\le8\) and \(4(d_1+d_2)=4(d_3+d_4)=1\).

Group the light pairs by their two original labels in the order \(12,13,14,23,24,34\). The group sizes are \((14,2,2,2,2,14)\). The four incidence patterns, each occurring in 208 eligible arrays, are
\[
 (4,1,0,1,0,3),\quad(4,0,1,0,1,3),\quad(3,0,0,1,1,4),\quad(3,1,1,0,0,4).
\]
The mean of the first coordinate under \(\mathbf p\) is \(14(d_1+d_2)=7/2\), so the first two patterns have total mass \(1/2\). For each light label \(i\), the mean count across the two groups joining it to the opposite pair is at least \(1/2\). By \eqref{eq:direction} this mean is \(2(2d_i+1/4)\), giving \(d_i\ge0\).

\subsection{To the left of \texorpdfstring{\(1/3\)}{1/3}}
There are \(43\binom32 2^2=516\) choices of representative, changing cubes and signs. Each has 32 eligible new arrays. Each array uses one vertex of the unchanged cube, with four choices of array per vertex. When \(\mathbf p\) is uniform on eight labels, each positive vertex on a changing cube must occur twice, once to offset the loss from its light label and once to give the required increase. Negative vertices cannot occur. The six triples of heavy label \(i\) must each occur \(n_i=8d_i\) times.

To test the 35 nonnegative integer quadruples with \(\sum_{i=5}^8n_i=4\), split the unchanged vertices into two groups of four. List the triple counts from the \(4^4\) choices per group. Check whether the required counts are the sum of one entry from each list. Only \((1,1,1,1)\) passes, in all 516 cases.

\section{An explicit interval to the left of \texorpdfstring{\(1/9\)}{1/9}}\label{app:separation}
Let \(\qq\) minimize \(C\) at \(a<1/9\) with \(H(\qq)-H(\uu)<1/12\). By Appendix~\ref{app:local}, \(\qq\) rounds to a middle configuration \(\qq^0\) with \(0<r<1/48\). Use \(\mathbf d,\mathbf p\) as in \eqref{eq:direction}.

\subsection{Reduction to an edge on the original triple support}
The heavy losses are nonnegative and all six light pair sums are nonnegative. Thus \(0\le\sum_{i=1}^4d_i\le1\). If one light loss is \(-t<0\), the other three are at least \(t\), so \(t\le1/2\). Every loss is at most one and the original weights lie in \([1/16,1/4]\). With \(\mathbf v=\qq-\qq^0\),
\[
 r^{-1}D_{\mathbf v}H(\qq)=\log(1/r)+H(\mathbf p)+\sum_i d_i\log q_i
 \ge\log(1/r)-5>0.
\]
Since \(D_{\mathbf v}A(\qq)\le a-1/9<0\), Lemma~\ref{lem:edge} applies with \(-\mathbf v\).

Let \(S\) be the original triple support, \(e=\Pr(Y\notin S)\), and \(\mathcal U\) the set of new arrays supported in \(S\). We first show that either \(e=0\) or \(e\ge r/150\). For each representative the files list feasible directions on \(\mathcal U\). If every new label of a listed direction has positive weight in \(\qq\), a small step from \(\qq^0\) along that direction stays on the same edge. Normalization then forces the directions to coincide, giving \(e=0\).

Otherwise the omitted arrays in \(\mathcal U\) contain an inclusion-minimal set \(J\) meeting every listed support. For each such \(J\) the program checks a rational vector \(\mathbf y\) satisfying
\[
 \mathbf y^{\mathsf T}\MM_{\rm old}=0,\qquad
 \mathbf y^{\mathsf T}\MM_T\ge1\quad(T\in\mathcal U\setminus J),\qquad
 \sum_j\max\{-y_j,0\}\le24 .
\]
Every column is binary, so its scalar product with \(\mathbf y\) is at least \(-24\). If \(\beta\) is the mass outside \(\mathcal U\) under \(\mathbf p\), multiplying \eqref{eq:direction} by \(\mathbf y^{\mathsf T}\) gives \(0\ge1-\beta-24\beta\). Such arrays have at least one row outside \(S\), whence \(e\ge r\beta/6\ge r/150\).

We now exclude \(e\ge r/150\). Put \(m_v=36w_v\) for each triple \(v\). These probabilities sum to one on each coordinate line. Color the vertices of the single binary cube in \(S\) by alternating signs \(\sigma_v\in\{-1,1\}\), and put \(k_v=\sigma_v(m_v-1/2)\). Their mean satisfies \(|\bar k|\le3r/4\), since original arrays have zero parity imbalance and a new array has imbalance at most one in absolute value. For adjacent vertices, \(|k_v-k_w|\) equals the mass outside the cube on their common line in units of \(1/36\). It is at most \(6r\), and the sum over the twelve edges is at most \(36e\), since an outside triple lies on at most one such line. Consequently
\[
 \sum_v k_v^2\le8\bar k^2+\tfrac12\sum_{v\sim w}(k_v-k_w)^2
 \le\tfrac92r^2+108re .
\]
The first inequality follows by expanding in the eight parity characters of the binary cube. A character involving \(j\) coordinates has Laplacian eigenvalue \(2j\).

On the cube, \(m_v\ge1/2-6r\). In Taylor's inequality for \(\eta\) at \(1/2\), the total linear term is nonnegative since \(\eta'(1/2)<0\) and \(\sum_{v\ {\rm on\ cube}}m_v\le4\). Outside \(S\), \(m_v\le6r\). Using \(36A=\sum_v\eta(m_v)\) and \(\eta''(t)=-1/(t\ln2)\) gives
\[
 A-\tfrac19\ge e\left(\log\tfrac1{6r}-\frac{3r}{(1-12r)\ln2}\right)
            -\frac{r^2}{8(1-12r)\ln2}.
\]
For \(r<1/48\), the coefficient of \(e\) exceeds two and the last term has magnitude less than \(r/150\). Thus \(e\ge r/150\) would imply \(A>1/9\), proving \(e=0\).

\subsection{Comparison of the remaining directions}
Let \(z\) be the absolute value of the mean signed vertex count on the cube under \(\mathbf p\). Then \(0\le z\le1\). The alternating probabilities give \(A=A_L(1-3rz/2)\), so \(z>0\). The program verifies the following counts, including \(8+4\cdot484=1\,944\) separating vectors.
\begin{center}
\small
\begin{tabular}{@{}lrrrrr@{}}
\toprule
Representative & \(z=0\) & \(0<z<1\) & \(z=1\), uniform \(\mathbf p\) & \(z=1\), other & Sets \(J\)\\\midrule
0 & 5 & 0 & 0 & 0 & 8\\
16, 17, 224, 225 (each) &5&42&4&4&484\\
\bottomrule
\end{tabular}
\end{center}
For \(z>0\), all four light losses equal \(z/8\), and \(0\le d_i\le2/7\) on heavy labels. For \(0<z<1\) the checks give \(z\le16/17\) and \(H(\mathbf p)\ge-\log\sum_Tp_T^2\ge3z\). The last inequality is checked in rational arithmetic by raising \(2^{3z}\sum_Tp_T^2\le1\) to the denominator of \(z\). At \(z=1\), the uniform case gives \(\mathbf P(3r/2)\) in \eqref{eq:sharedweights}. The other case has one new weight \(1/6\) and ten of \(1/12\) under \(\mathbf p\), giving \(H(\mathbf p)=\log12-1/6\).

Compare \(\qq\) with \(\mathbf P(x)\) for \(x=3rz/2\). The two laws give the same \(A\) and have the same light weights. Their total heavy losses are \(r(1-z/2)\) and \(rz/2\), respectively. On \([2u-2/(7\cdot48),2u]\), we have \(1\le\eta'(t)\le5/4\). The difference in heavy entropy contributions, divided by \(r\), is therefore at least \(-\frac54(1-z/2)+z/2\). The new labels contribute \(r\log(1/r)+rH(\mathbf p)\) in \(\qq\) and \(rz\log(1/(rz))+3rz\) in the comparison law. Adding gives
\[
 \frac{H(\qq)-H(\mathbf P(x))}{r}\ge
 (1-z)\big(\log(1/r)-\tfrac54\big)+z\log z+H(\mathbf p)-3z-z/8 .
\]
For \(0<z<1\), the right side is positive by \(z\log z\ge-(1-z)\log\mathrm e\), \(z\le16/17\) and \(r<1/48\). For \(z=1\) the nonuniform case also gives strict positivity. Hence \(C(\qq)\ge C_L(1-x)\), with equality only for the sixteen weights of \(\mathbf P(x)\).

\clearpage
\pdfbookmark[1]{Acknowledgment of AI Assistance}{ai-assistance}
\section*{Acknowledgment of AI Assistance}
The authors used ChatGPT (OpenAI) to develop array constructions, bounds and proofs of the local formulas for \(g_6\) in Section~\ref{sec:six}, to prepare and run computational checks, and to assist with the writing and figures. The authors take full responsibility for the results and their presentation.

\pdfbookmark[1]{References}{references}

\end{document}